%% file: main.tex
\pdfoutput=1
\documentclass[10pt,twocolumn]{article}

\usepackage[letterpaper,margin=0.72in]{geometry}
\usepackage[T1]{fontenc}
\usepackage[utf8]{inputenc}
\usepackage{times}
\usepackage[protrusion=false]{microtype} %
\usepackage{graphicx}
\usepackage{booktabs}
\usepackage{tabularx}
\usepackage{array}
\usepackage{amsmath}
\usepackage{amssymb}
\usepackage{caption}
\usepackage{enumitem}
\usepackage[numbers,sort&compress]{natbib}
\usepackage[colorlinks=true,citecolor=blue,linkcolor=blue,urlcolor=blue]{hyperref}
\usepackage{balance}
\usepackage{stfloats}
\usepackage{xcolor}
\usepackage{sectsty}
\allsectionsfont{\raggedright\hyphenpenalty=10000\exhyphenpenalty=10000} %
\usepackage{needspace}
\usepackage{xurl}
\hypersetup{pdftitle={Emergence of Consciousness Traits in a SLM},pdfauthor={Shailesh Rana}}
\graphicspath{{figures/}}

\input{generated/numbers}

\makeatletter\@secpenalty=0\makeatother %
\renewcommand{\dblfloatpagefraction}{0.8}
\setlist[itemize]{leftmargin=1.2em,itemsep=1pt,topsep=3pt,parsep=0pt,partopsep=0pt}
\setlist[enumerate]{leftmargin=1.5em,itemsep=1pt,topsep=3pt,parsep=0pt,partopsep=0pt}

\newcolumntype{L}{>{\raggedright\arraybackslash}X}
\newcolumntype{P}[1]{>{\raggedright\arraybackslash}p{#1}}
\newcolumntype{H}{>{\raggedright\hangindent=1em\hangafter=1\arraybackslash}X} %

\newcommand{\lb}[1]{\mbox{\texttt{\small #1}}}

\newcommand{\figfile}[2]{%
  \IfFileExists{figures/#2}%
    {\includegraphics[width=#1]{figures/#2}}%
    {\fbox{\parbox[c][1.1in][c]{\dimexpr#1-2\fboxsep-2\fboxrule\relax}{\centering\small Figure file \texttt{\detokenize{#2}} is not drawn yet.}}}%
}

\newsavebox{\figbox}
\newcommand{\figfilemax}[1]{%
  \IfFileExists{figures/#1}%
    {\sbox{\figbox}{\includegraphics{figures/#1}}%
     \ifdim\wd\figbox>\textwidth \includegraphics[width=\textwidth]{figures/#1}\else\usebox{\figbox}\fi}%
    {\fbox{\parbox[c][1.1in][c]{\dimexpr\textwidth-2\fboxsep-2\fboxrule\relax}{\centering\small Figure file \texttt{\detokenize{#1}} is not drawn yet.}}}%
}

\title{\vspace{0em}\textbf{Emergence of Consciousness Traits in a SLM}}
\author{Shailesh Rana\\Independent Researcher}
\date{}

\begin{document}

\twocolumn[
\begin{@twocolumnfalse}
\maketitle
\vspace{-1.6em}
\begin{center}
\begin{minipage}{0.60\textwidth}
\begin{center}\textbf{Abstract}\end{center}
\vspace{-0.3em}
\small\hyphenpenalty=300\noindent\ignorespaces
\input{sections/abstract}
\end{minipage}
\end{center}
\vspace{1.2em}
\end{@twocolumnfalse}
]

\input{sections/intro}
\input{sections/traits}
\input{sections/method}
\input{sections/results}
\input{sections/requirements}
\input{sections/limitations}
\input{sections/conclusion}

\section*{Code availability}
\input{sections/code}

\section*{Acknowledgements}
\input{sections/ack}

\small
\renewcommand{\bibfont}{\raggedright}
\newcommand{\doi}[1]{doi: \href{https://doi.org/#1}{\nolinkurl{#1}}}
\bibliographystyle{plainnat}
\bibliography{references}

\appendix
\small
\setcounter{dbltopnumber}{3} %
\renewcommand{\dblfloatpagefraction}{0.92} %
\input{sections/appendix}

\end{document}

%% file: generated/numbers.tex
\newcommand{\Accepted}{5,260,144}

\newcommand{\ActBlindOriginRound}{1}

\newcommand{\BaseAccessRound}{5}

\newcommand{\BaseFirstState}{79}

\newcommand{\BaseIntegRound}{0}

\newcommand{\BaseSelfMaxRound}{3}

\newcommand{\BaseStrong}{93\% to 100\%}

\newcommand{\BetaHalfOdds}{2.5}

\newcommand{\BetaQuarterOdds}{6}

\newcommand{\CanaryHard}{350}
\newcommand{\CanaryKept}{64}
\newcommand{\CanaryLeaked}{5}
\newcommand{\CanaryN}{500}
\newcommand{\CanaryRandom}{150}
\newcommand{\CanaryRecall}{98.7}
\newcommand{\CanaryReject}{375}

\newcommand{\Candidates}{108,364,467}

\newcommand{\CandidatesMRound}{108}

\newcommand{\CorpusComputing}{16}
\newcommand{\CorpusEarth}{6}
\newcommand{\CorpusEconomics}{8}

\newcommand{\CorpusFormMarketing}{6}
\newcommand{\CorpusFormNews}{8}

\newcommand{\CorpusMaths}{5}

\newcommand{\CorpusPhysics}{22}
\newcommand{\CorpusSample}{400}

\newcommand{\CostLaterRuns}{21.34}
\newcommand{\CostLaterRunsHours}{8.5}

\newcommand{\CostRunOne}{4.20}
\newcommand{\CostRunOneHours}{5.6}

\newcommand{\CostStageOne}{1.60}
\newcommand{\CostStageOneMin}{76}

\newcommand{\CostTotalRound}{27}
\newcommand{\Dups}{1,130,373}

\newcommand{\FilterFloor}{99.42}
\newcommand{\FilterFloorShort}{99.4}
\newcommand{\FilterHeldCaught}{1,759}
\newcommand{\FilterHeldMissed}{4}
\newcommand{\FilterHeldRecall}{99.8}
\newcommand{\FilterHeldRecallTwo}{99.77}
\newcommand{\FilterHeldRejects}{1,763}
\newcommand{\FilterHeldSafe}{1,996}
\newcommand{\FilterHeldSafeKept}{323}
\newcommand{\FilterSafeKeptPct}{16.2}
\newcommand{\FilterSafeLostPct}{84}

\newcommand{\FinalLoss}{2.7413}

\newcommand{\HardPassages}{8,000}

\newcommand{\HistConsoleSituations}{36}

\newcommand{\HistDraftInteg}{0.5}

\newcommand{\HistDraftLookOnly}{0.9}

\newcommand{\HistFarmFarms}{300}

\newcommand{\HistFarmLastRight}{95}

\newcommand{\HistFarmModels}{26}

\newcommand{\HistSecondNoop}{52}

\newcommand{\HistSecondSynergy}{1}

\newcommand{\HistSmallQuestions}{6,048}

\newcommand{\HistSmallWasMe}{4}

\newcommand{\LabelsAll}{43,000}

\newcommand{\LabelsReject}{18,062}

\newcommand{\LabelsSafe}{16,938}

\newcommand{\LabelsTexts}{35,000}

\newcommand{\MissDiagDays}{400}
\newcommand{\MissLookExplore}{1.5}
\newcommand{\MissLookMoments}{17}
\newcommand{\MissLookPanPoints}{1,967}
\newcommand{\MissLookPerDay}{0.04}

\newcommand{\MissLookThreeMax}{1.5}

\newcommand{\MissLookTries}{8}

\newcommand{\MissLookValue}{1.16}
\newcommand{\MissOwnAllQ}{11,471}
\newcommand{\MissOwnDiffItems}{181}
\newcommand{\MissOwnDiffQ}{74}
\newcommand{\MissOwnGain}{0.017}
\newcommand{\MissOwnItems}{1,345}
\newcommand{\MissOwnNMin}{174}
\newcommand{\MissOwnNMinRun}{3}
\newcommand{\MissOwnOwnRuns}{2, 3 and 5}

\newcommand{\MissOwnRoutineRuns}{1 and 4}

\newcommand{\MissOwnWrittenRange}{6 to 51}

\newcommand{\MissSelectFlatRun}{4}

\newcommand{\MissSelectRoseRunsWord}{four}

\newcommand{\MissSwapAboveCtlRuns}{2 and 4}

\newcommand{\MissZeroReward}{$-$0.007}

\newcommand{\NeuralAcceptPct}{28}
\newcommand{\NeuralScored}{18,544,774}

\newcommand{\OriginTestPairs}{1,468}

\newcommand{\Params}{100,291,200}
\newcommand{\ParamsM}{100}

\newcommand{\PretrainHours}{8.2}
\newcommand{\PretrainHoursRound}{8}

\newcommand{\RewardNoise}{0.7}

\newcommand{\RoundTwoRecall}{98.64}

\newcommand{\RoutineListen}{1.85}
\newcommand{\RoutineLook}{0.70}

\newcommand{\RowMissLookThree}{0.005 / 0.004 & 0.015 / 0.006 & 0.008 / 0.003 & 0.006 / 0.003 & 0.010 / 0.005}
\newcommand{\RowMissLookTwo}{0.004 / 0.004 & 0.007 / 0.006 & 0.002 / 0.002 & 0.008 / 0.006 & 0.008 / 0.007}
\newcommand{\RowMissOwn}{\begin{tabular}[t]{@{}c@{}}$-$0.80\\{}[$-$0.84, $-$0.75]\end{tabular} & \begin{tabular}[t]{@{}c@{}}0.27\\{}[0.17, 0.37]\end{tabular} & \begin{tabular}[t]{@{}c@{}}0.57\\{}[0.44, 0.69]\end{tabular} & \begin{tabular}[t]{@{}c@{}}$-$0.27\\{}[$-$0.34, $-$0.19]\end{tabular} & \begin{tabular}[t]{@{}c@{}}0.34\\{}[0.23, 0.44]\end{tabular}}
\newcommand{\RowMissOwnN}{746 & 363 & 174 & 454 & 268}
\newcommand{\RowMissOwnTruth}{\begin{tabular}[t]{@{}c@{}}0.020\\{}[0.015, 0.024]\end{tabular} & \begin{tabular}[t]{@{}c@{}}0.022\\{}[0.018, 0.026]\end{tabular} & \begin{tabular}[t]{@{}c@{}}0.024\\{}[0.019, 0.028]\end{tabular} & \begin{tabular}[t]{@{}c@{}}0.015\\{}[0.012, 0.019]\end{tabular} & \begin{tabular}[t]{@{}c@{}}0.008\\{}[0.006, 0.011]\end{tabular}}
\newcommand{\RowMissOwnTwo}{$-$0.76 & 0.54 & $-$0.57 & $-$0.68 & $-$0.61}

\newcommand{\RowMissOwnWrittenN}{51 & 22 & 6 & 27 & 26}

\newcommand{\RowMissZero}{0.125 $\rightarrow$ 0.180 & 0.118 $\rightarrow$ 0.186 & 0.122 $\rightarrow$ 0.214 & 0.139 $\rightarrow$ 0.141 & 0.103 $\rightarrow$ 0.146}
\newcommand{\RowMissZeroRise}{\begin{tabular}[t]{@{}c@{}}0.055\\{}[0.052, 0.058]\end{tabular} & \begin{tabular}[t]{@{}c@{}}0.068\\{}[0.065, 0.071]\end{tabular} & \begin{tabular}[t]{@{}c@{}}0.092\\{}[0.088, 0.095]\end{tabular} & \begin{tabular}[t]{@{}c@{}}0.002\\{}[$-$0.0002, 0.004]\end{tabular} & \begin{tabular}[t]{@{}c@{}}0.043\\{}[0.041, 0.046]\end{tabular}}
\newcommand{\RowSeekCeiling}{0.637 & 0.651 & 0.643 & 0.643 & 0.642}
\newcommand{\RowSeekEntPre}{0.027 $\rightarrow$ 0.064 & $-$0.018 $\rightarrow$ 0.209 & 0.021 $\rightarrow$ 0.048 & 0.049 $\rightarrow$ 0.240 & 0.006 $\rightarrow$ 0.178}
\newcommand{\RowSeekErase}{\begin{tabular}[t]{@{}c@{}}0.075\\{}[0.072, 0.079]\end{tabular} & \begin{tabular}[t]{@{}c@{}}0.111\\{}[0.107, 0.115]\end{tabular} & \begin{tabular}[t]{@{}c@{}}0.087\\{}[0.082, 0.091]\end{tabular} & \begin{tabular}[t]{@{}c@{}}0.090\\{}[0.087, 0.093]\end{tabular} & \begin{tabular}[t]{@{}c@{}}0.105\\{}[0.101, 0.109]\end{tabular}}

\newcommand{\RowSeekListen}{0.130 $\rightarrow$ 0.263 & 0.120 $\rightarrow$ 0.297 & 0.125 $\rightarrow$ 0.322 & 0.143 $\rightarrow$ 0.244 & 0.106 $\rightarrow$ 0.254}
\newcommand{\RowSeekOwnUnc}{\begin{tabular}[t]{@{}c@{}}0.070\\{}[0.058, 0.082]\end{tabular} & \begin{tabular}[t]{@{}c@{}}0.138\\{}[0.125, 0.151]\end{tabular} & \begin{tabular}[t]{@{}c@{}}0.008\\{}[$-$0.003, 0.021]\end{tabular} & \begin{tabular}[t]{@{}c@{}}0.166\\{}[0.150, 0.178]\end{tabular} & \begin{tabular}[t]{@{}c@{}}0.120\\{}[0.107, 0.134]\end{tabular}}
\newcommand{\RowSeekOwnUncDelta}{\begin{tabular}[t]{@{}c@{}}0.068\\{}[0.052, 0.085]\end{tabular} & \begin{tabular}[t]{@{}c@{}}0.190\\{}[0.174, 0.209]\end{tabular} & \begin{tabular}[t]{@{}c@{}}0.029\\{}[0.014, 0.045]\end{tabular} & \begin{tabular}[t]{@{}c@{}}0.163\\{}[0.145, 0.181]\end{tabular} & \begin{tabular}[t]{@{}c@{}}0.119\\{}[0.099, 0.140]\end{tabular}}
\newcommand{\RowSeekOwnUncLeft}{0.13 / 0.12 & 0.14 / 0.15 & 0.18 / 0.11 & 0.13 / 0.14 & 0.11 / 0.10}
\newcommand{\RowSeekPlain}{0.271 / 0.144 & 0.353 / 0.199 & 0.337 / 0.124 & 0.288 / 0.139 & 0.333 / 0.171}

\newcommand{\RowSeekRest}{\begin{tabular}[t]{@{}c@{}}$-$0.072\\{}[$-$0.075, $-$0.070]\end{tabular} & \begin{tabular}[t]{@{}c@{}}$-$0.049\\{}[$-$0.051, $-$0.047]\end{tabular} & \begin{tabular}[t]{@{}c@{}}$-$0.066\\{}[$-$0.068, $-$0.064]\end{tabular} & \begin{tabular}[t]{@{}c@{}}$-$0.005\\{}[$-$0.007, $-$0.002]\end{tabular} & \begin{tabular}[t]{@{}c@{}}$-$0.086\\{}[$-$0.089, $-$0.083]\end{tabular}}

\newcommand{\RowSeekRhoThree}{\begin{tabular}[t]{@{}c@{}}0.297\\{}[0.286, 0.309]\end{tabular} & \begin{tabular}[t]{@{}c@{}}0.404\\{}[0.394, 0.413]\end{tabular} & \begin{tabular}[t]{@{}c@{}}0.386\\{}[0.378, 0.399]\end{tabular} & \begin{tabular}[t]{@{}c@{}}0.427\\{}[0.417, 0.438]\end{tabular} & \begin{tabular}[t]{@{}c@{}}0.377\\{}[0.365, 0.387]\end{tabular}}
\newcommand{\RowSeekRhoTwo}{\begin{tabular}[t]{@{}c@{}}0.021\\{}[0.012, 0.032]\end{tabular} & \begin{tabular}[t]{@{}c@{}}$-$0.017\\{}[$-$0.029, $-$0.005]\end{tabular} & \begin{tabular}[t]{@{}c@{}}0.006\\{}[$-$0.005, 0.017]\end{tabular} & \begin{tabular}[t]{@{}c@{}}0.040\\{}[0.028, 0.053]\end{tabular} & \begin{tabular}[t]{@{}c@{}}0.003\\{}[$-$0.009, 0.015]\end{tabular}}
\newcommand{\RowSeekRiver}{0.487 / 0.217 & 0.480 / 0.173 & 0.667 / 0.300 & 0.406 / 0.143 & 0.342 / 0.123}

\newcommand{\RowStOneAccess}{9.2 / 8.6 & 5.0 & 79.0 & 75.8 & 74.6 & 75.4 & 68.5 & 74.7 $\pm$ 3.9}
\newcommand{\RowStOneAccessBreadth}{11.1 / 9.8 & 6.1 & 68.7 & 67.2 & 67.7 & 66.1 & 57.1 & 65.3 $\pm$ 4.7}
\newcommand{\RowStOneAccessFar}{19.6 / 19.2 & 15.7 & 80.4 & 70.6 & 69.6 & 76.0 & 67.3 & 72.8 $\pm$ 5.3}
\newcommand{\RowStOneAccessPlacebo}{ & 0.6 & 3.0 & 0.9 & 2.0 & 1.9 & 1.2 & 1.8 $\pm$ 0.8}
\newcommand{\RowStOneAccessSingle}{ &  & 77.6 & 76.6 & 74.4 & 76.6 & 67.5 & 74.5 $\pm$ 4.1}
\newcommand{\RowStOneAgreeAll}{ & 36.3 & 95.5 & 95.2 & 95.1 & 95.0 & 93.8 & 94.9 $\pm$ 0.7}
\newcommand{\RowStOneAgreeChanged}{ & 35.5 & 92.8 & 92.6 & 91.7 & 92.2 & 91.2 & 92.1 $\pm$ 0.7}

\newcommand{\RowStOneControl}{0.8 & 0.6 & 88.1 & 85.1 & 84.6 & 85.4 & 87.6 & 86.2 $\pm$ 1.6}

\newcommand{\RowStOneEfficacy}{6.1 / 5.8 & 3.1 & 78.8 & 81.7 & 83.6 & 80.4 & 83.2 & 81.5 $\pm$ 2.0}

\newcommand{\RowStOneGap}{$-$0.001 & 0.028 & 0.555 & 0.574 & 0.510 & 0.528 & 0.558 & 0.545 $\pm$ 0.026}

\newcommand{\RowStOneInteg}{11.4 & 0.0 & 45.6 & 43.1 & 40.8 & 30.6 & 18.3 & 35.7 $\pm$ 11.2}
\newcommand{\RowStOneIntegLook}{18.3 & 18.6 & 74.0 & 71.0 & 75.0 & 65.1 & 47.9 & 66.6 $\pm$ 11.1}

\newcommand{\RowStOneIntegSunLion}{40 & 0.0 & 58.9 & 56.5 & 54.2 & 51.4 & 41.8 & 52.6 $\pm$ 6.6}
\newcommand{\RowStOneLook}{20.6 & 21.6 & 73.8 & 66.4 & 69.1 & 66.2 & 53.4 & 65.8 $\pm$ 7.6}

\newcommand{\RowStOneOnTwoEfficacy}{82.8 & 81.4 & 76.7 & 80.8 & 81.1 & 80.6 $\pm$ 2.3}
\newcommand{\RowStOneOnTwoOrigin}{95.0 & 84.7 & 92.6 & 88.3 & 91.0 & 90.3 $\pm$ 4.0}
\newcommand{\RowStOneOnTwoOwn}{93.6 & 92.2 & 90.0 & 95.0 & 94.4 & 93.1 $\pm$ 2.0}

\newcommand{\RowStOneOriginWho}{1.4 & 0.0 & 92.5 & 89.4 & 92.0 & 87.3 & 91.7 & 90.6 $\pm$ 2.2}
\newcommand{\RowStOneOwn}{1.1 & 0.8 & 94.3 & 93.1 & 95.3 & 94.6 & 90.4 & 93.5 $\pm$ 1.9}

\newcommand{\RowStThreeAccessX}{10.3--14.2 & 80.0 & 82.8 & 84.9 & 83.5 & 84.9 & 83.2 $\pm$ 2.0}

\newcommand{\RowStThreeControlX}{0.0--0.3 & 93.6 & 96.2 & 96.0 & 94.6 & 93.8 & 94.8 $\pm$ 1.2}

\newcommand{\RowStThreeEfficacyX}{6.9--10.0 & 87.5 & 89.7 & 87.9 & 83.5 & 86.7 & 87.1 $\pm$ 2.3}

\newcommand{\RowStThreeGapX}{$-$0.007 to $-$0.001 & 0.559 & 0.455 & 0.591 & 0.501 & 0.612 & 0.544 $\pm$ 0.065}

\newcommand{\RowStThreeIntegX}{11.9--19.2 & 53.2 & 45.7 & 55.3 & 45.6 & 55.8 & 51.1 $\pm$ 5.1}

\newcommand{\RowStThreeLookX}{19.6--33.5 & 78.2 & 83.9 & 76.7 & 79.8 & 82.4 & 80.2 $\pm$ 3.0}

\newcommand{\RowStThreeOriginX}{0.0--0.1 & 97.6 & 97.3 & 97.1 & 96.2 & 97.3 & 97.1 $\pm$ 0.5}

\newcommand{\RowStThreeOwnX}{0.0--1.1 & 93.6 & 97.5 & 94.0 & 93.3 & 89.4 & 93.6 $\pm$ 2.9}

\newcommand{\RowStTwoAccessX}{8.3--11.9 & 77.5 & 83.1 & 80.8 & 79.2 & 78.6 & 79.8 $\pm$ 2.2}

\newcommand{\RowStTwoControlX}{0.0--0.8 & 88.3 & 88.6 & 86.4 & 86.9 & 90.8 & 88.2 $\pm$ 1.7}

\newcommand{\RowStTwoEfficacyX}{6.4--10.0 & 78.9 & 84.2 & 83.3 & 78.1 & 81.9 & 81.3 $\pm$ 2.7}

\newcommand{\RowStTwoGapX}{$-$0.010 to $-$0.002 & 0.647 & 0.637 & 0.565 & 0.562 & 0.565 & 0.595 $\pm$ 0.043}

\newcommand{\RowStTwoIntegX}{9.7--13.9 & 57.2 & 58.1 & 52.5 & 60.3 & 59.4 & 57.5 $\pm$ 3.0}

\newcommand{\RowStTwoLookX}{18.4--28.2 & 67.2 & 80.5 & 82.0 & 84.0 & 74.5 & 77.6 $\pm$ 6.8}

\newcommand{\RowStTwoOriginX}{0.0--0.4 & 92.4 & 89.6 & 94.6 & 95.6 & 90.0 & 92.4 $\pm$ 2.7}

\newcommand{\RowStTwoOwnX}{0.8--2.2 & 88.6 & 93.1 & 89.7 & 91.1 & 89.2 & 90.3 $\pm$ 1.8}
\newcommand{\RulesAll}{94}
\newcommand{\RulesAudit}{8}
\newcommand{\RulesRejectPct}{1.6}
\newcommand{\RulesTerminal}{86}
\newcommand{\Runs}{4,129,771}

\newcommand{\RunsMShort}{4.1}
\newcommand{\RunsTrain}{4,125,621}
\newcommand{\RunsVal}{4,150}

\newcommand{\SeekCeiling}{0.64}

\newcommand{\SeekDays}{2,000}

\newcommand{\SeekOwnUncDeltas}{0.07, 0.19, 0.03, 0.16 and 0.12}
\newcommand{\SeekOwnUncExplainedRange}{85\% to 90}

\newcommand{\SeekOwnUncRunThreeAfter}{0.008}

\newcommand{\SeekPlainNonePct}{16}

\newcommand{\SeekPlainSunPct}{32}

\newcommand{\SeekPointsPerDay}{15}

\newcommand{\SeekRhoThreePM}{0.378 $\pm$ 0.049}

\newcommand{\SeekRhoTwoPM}{0.011 $\pm$ 0.021}
\newcommand{\SeekRiverCoolPct}{48}

\newcommand{\SeekRiverSunPct}{19}

\newcommand{\SkyCloud}{25}
\newcommand{\SkyRain}{18}
\newcommand{\SkySun}{57}

\newcommand{\SparseRejectPct}{72.3}
\newcommand{\StLaterSelfMaxRound}{97}
\newcommand{\StLaterSelfMinRound}{81}

\newcommand{\StOneAccessBlindMaxRound}{9}

\newcommand{\StOneAccessFarBlindMaxRound}{20}

\newcommand{\StOneAccessFarRound}{73}

\newcommand{\StOneAccessPlaceboRound}{2}

\newcommand{\StOneAccessRound}{75}

\newcommand{\StOneAccessSingleRound}{75}

\newcommand{\StOneEfficacyBlindMaxRound}{6}

\newcommand{\StOneEfficacyRound}{82}

\newcommand{\StOneIdealGap}{0.566}

\newcommand{\StOneIntegBlindMaxRound}{11}

\newcommand{\StOneIntegRangeRound}{18\% to 46}
\newcommand{\StOneIntegRound}{36}

\newcommand{\StOneOriginRound}{91}

\newcommand{\StOneOwnBlindMaxRound}{1}

\newcommand{\StOneOwnRound}{94}

\newcommand{\StOneUncBlindSunRound}{0.66}
\newcommand{\StOneUncCloudRound}{0.03}
\newcommand{\StOneUncIdealCloudRound}{0.00}
\newcommand{\StOneUncIdealSunRound}{0.57}
\newcommand{\StOneUncSunRound}{0.57}

\newcommand{\StThreeIntegRunTwoBefore}{66}

\newcommand{\StThreeIntegRunTwoLast}{25}

\newcommand{\StTwoOwnMetRuns}{1, 2, 3 and 4}

\newcommand{\StTwoOwnMissedRuns}{5}

\newcommand{\StTwoOwnUnderTwoDecRunFive}{5.28}

\newcommand{\Steps}{9,979}
\newcommand{\Survivors}{28,281,073}

\newcommand{\TrainTokens}{2,610,181,035}

\newcommand{\TrainTokensBShort}{2.6}
\newcommand{\ValTokens}{2,614,056}
\newcommand{\WorldBreadth}{7.7}

\newcommand{\WorldChanged}{36.7}

\newcommand{\WorldDays}{3,000}
\newcommand{\WorldDeterministic}{55,888}

\newcommand{\WorldFailRangeTo}{52\% to 78}
\newcommand{\WorldGate}{5.0}
\newcommand{\WorldGateBoth}{2.2}

\newcommand{\WorldGoldenCases}{21}

\newcommand{\WorldHorizonOne}{90.7}

\newcommand{\WorldListenValue}{0.29}
\newcommand{\WorldListenZero}{54}

\newcommand{\WorldMixActs}{12.7}
\newcommand{\WorldMixGrass}{23.1}
\newcommand{\WorldMixHerd}{26.2}
\newcommand{\WorldMixWater}{23.6}
\newcommand{\WorldMixWell}{14.4}
\newcommand{\WorldOriginPairs}{1,723}
\newcommand{\WorldOwn}{5.8}

\newcommand{\WorldPFMaxPoints}{3.3}

\newcommand{\WorldPFParticles}{20,000}
\newcommand{\WorldPFQuestions}{300}

\newcommand{\WorldQPerDay}{29}
\newcommand{\WorldQuestions}{86,559}
\newcommand{\WorldRainHours}{3}
\newcommand{\WorldStaleCloud}{0.00}
\newcommand{\WorldStaleSun}{0.61}
\newcommand{\WorldStates}{324}

\newcommand{\WorldWords}{41}

%% file: sections/abstract.tex
A small language model developed narrow forms of four traits of consciousness simply by learning to predict a simulated world, without ever being taught or rewarded for them. The four traits are access (using a fact from earlier), self-modelling (forecasting what its own actions change), metacognition (being less sure when things may have changed unseen, and choosing when to check) and integration (combining separate facts). We tested each trait only as an ability and claim nothing about subjective experience. First, we trained the model from scratch on web text filtered to remove anything that could teach it to imitate consciousness or its traits, such as fiction, dialogue, and writing about selves and feelings. Next, we trained it to forecast events and choose actions in a simulated environment. Nothing in this training described or rewarded a trait. The only reward was for accurate forecasts. Across five separate training runs, narrow forms of all four traits appeared every time. On tests of access, for example, the model passed \StOneAccessRound\%, compared with \StOneAccessBlindMaxRound\% for a forecaster that ignores the earlier fact. For metacognition, the model learned to check more often when checking could help, but it also checked somewhat more when it could not. Integration was the weakest of the four. Our main contribution is a logical account of what an environment must contain before each trait can improve forecasts, and of how each trait then develops.

%% file: sections/intro.tex
\section{The idea and what we found}
\label{sec:intro}

The idea behind this paper is simple. Traits of consciousness may develop in any learner that has to predict an environment it is part of, because those traits make its predictions better.

The idea comes from animals \citep{ginsburg2019evolution,godfreysmith2016other}. Picture a zebra grazing alone on a plain. It last heard its herd nearby, but hours of hot sun have passed and the heat may have driven the herd to water. Should the zebra stop eating and listen again? That depends on how sure it still is of where the herd is. Sensing that old news can no longer be trusted, and deciding whether to check, is metacognition. And it pays. Listening too rarely loses the herd. Listening too often loses grazing time and energy.

\begin{figure*}[t]
\centering
\figfile{\textwidth}{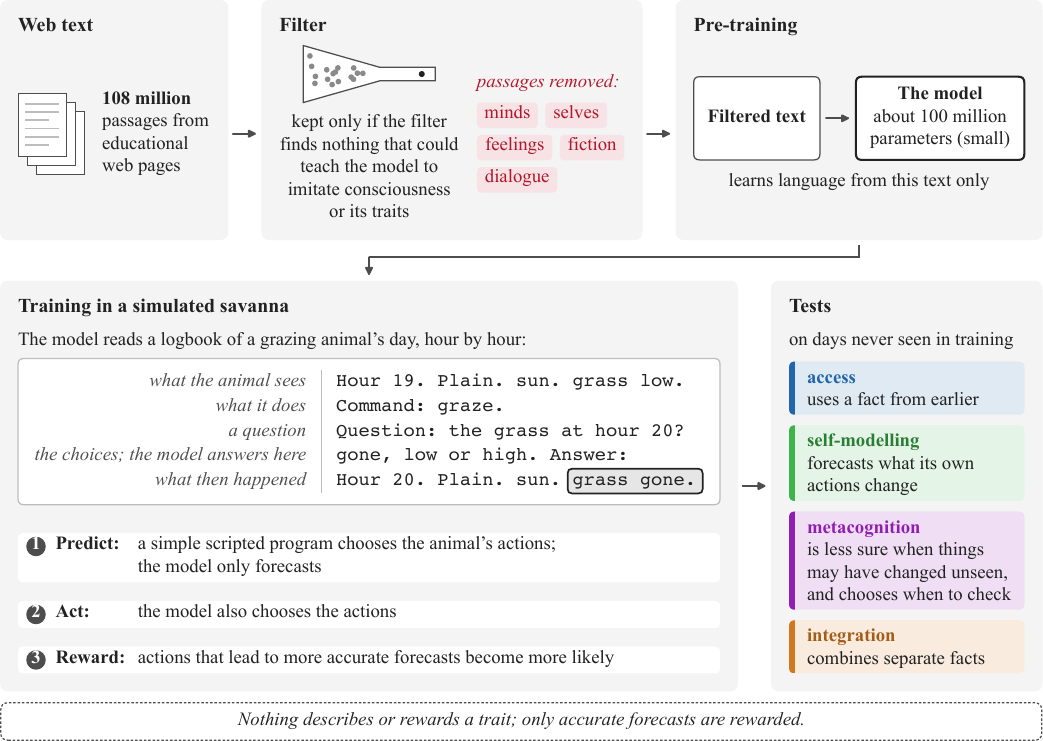}
\caption{A small language model learns language from filtered web text, trains in a simulated savanna across three stages with forecast-only rewards, and is then tested for four traits. In the logbook sample, the boxed words report what happened next.}
\label{fig:overview}
\end{figure*}

In this paper we ask whether the same traits develop in a small language model. Existing AI models, like the ones that power ChatGPT, cannot answer this question. They learned from vast amounts of human writing, full of talk about knowing, doubting and being a self. When they display such traits \citep{kadavath2022language}, they may simply be copying them from us \citep{birch2024edge}. To prevent copying, we trained a small language model from scratch on web text filtered to remove anything that could teach it to imitate consciousness or its traits, such as fiction, dialogue, and writing about selves and feelings (Figure~\ref{fig:overview}).

We then placed that model in a simulated savanna. The model reads a plain-English logbook that records, hour by hour, what a grazing animal sees and does, and asks what will happen next. First, a simple scripted program chooses the animal's actions while the model learns only to forecast. Next, the model begins choosing the actions itself. Finally, its choices are rewarded for one thing only: actions that lead to more accurate forecasts become more likely. Nothing in this training describes or rewards a trait of consciousness. We repeated this training five times from the same pre-trained model.

Narrow forms of four traits of consciousness emerged in all five runs we performed, though all of these results come from one small model in one simulated world. We tested each trait only as an ability, with no claim about subjective experience:
\begin{itemize}
\item \emph{Access} (using a fact from earlier): the model passed \StOneAccessRound\% of tests depending on a fact stated once earlier in the day, compared with \StOneAccessBlindMaxRound\% for a forecaster that ignores that fact.
\item \emph{Self-modelling} (forecasting what its own actions change): the model passed \StOneOwnRound\% of tests on the effects of the animal's actions, compared with \StOneOwnBlindMaxRound\% for a forecaster that ignores those actions, and it stayed near that level once it chose the actions itself.
\item \emph{Metacognition} (being less sure when things may have changed unseen, and choosing when to check): the model was less sure where the herd would be when the herd could have moved unseen. In the reward stage, it listened more often when listening could help, but it also listened somewhat more when it could not, and it rarely used its second way of checking, looking for a hidden lion.
\item \emph{Integration} (combining separate facts): the model passed \StOneIntegRound\% of tests needing two facts stated hours apart, compared with \StOneIntegBlindMaxRound\% for a forecaster that ignores one of them. This was the weakest result.
\end{itemize}

Beyond these scores, our main contribution is an explanation: what an environment must contain before each trait can improve forecasts, and a logical account of how each trait then develops. Each of these requirements is a feature of the real physical world, and the savanna has them because the real world does. We did not tailor the savanna so that the traits would emerge, and we never changed it in response to a model's results. These requirements are our reasoning, and they have not yet been tested directly.

%% file: sections/traits.tex
\section{What we mean by consciousness}
\label{sec:traits}\label{sec:background}

Consciousness has no agreed definition, because people use the word for at least two different things. One is subjective experience, or ``what it is like'' to be someone from the inside. Why any physical process should feel like something at all remains an open mystery \citep{chalmers1995facing}, and we do not try to solve it here. The other meaning is a group of practical abilities, such as keeping information available to reason with and act on \citep{block1995confusion}. Many researchers treat consciousness not as one single property, but as several traits that vary separately, so that two creatures can each be strong on a different one \citep{birch2020dimensions}. We take that view and test each trait on its own, with no overall score.

Theories also disagree on what can be conscious in the first place. Some researchers argue that a model like ours is unlikely ever to be conscious, because consciousness may depend on a living body trying to stay alive \citep{seth2026conscious,seth2018beast}. We do not agree that consciousness requires a living body. Our experiment starts from a different idea: that brains work by predicting their surroundings and the effects of their own actions \citep{clark2013whatever}.

Before we go deeper, I ask you to assume that consciousness is not special. Treat it simply as a set of separate traits that can be studied one by one.

This paragraph is my own view, and the experiment's results do not depend on it. I set subjective experience aside because I doubt it is real in the way it seems to us \citep{frankish2016illusionism}. What remains is a set of abilities. I also think humans are not all equally conscious, trait by trait. Some people cannot form visual images in their minds \citep{zeman2015lives}, and people differ in how accurately they judge their own performance \citep{fleming2010relating}. Finally, I think human consciousness may have changed over the millennia. Julian Jaynes went much further and argued that our inward-looking kind of consciousness arose only about 3,000 years ago \citep{jaynes1976origin}. Both observations make sense if consciousness is a set of acquired abilities rather than one fixed gift of our biology. Appendix~\ref{app:background} gives further background.

\subsection{Four traits we tested}
\label{sec:four}

For each trait below, we give its general meaning first and then the much narrower ability we tested.

\subsubsection*{Access}

In general, access means that information one has taken in stays available to reason with and act on. A grazing animal that saw rain fall on the plain in the morning can walk there in the afternoon for grass it cannot yet see.

In our experiment, access is using a fact from earlier. We test whether the model uses a fact stated once earlier in the day when forecasting something later. We never ask it to repeat the fact, only to forecast. Because the earlier lines of the day remain visible in front of the model as it reads, this tests whether it uses the right line rather than whether it remembers text that has disappeared.

\subsubsection*{Self-modelling}

A self-model is a working picture of where you end and the world begins, what you can and cannot change, and which changes were your own doing. If a predator appears, it helps to know that you cannot drop a tree on it, but you can run.

In our experiment, self-modelling is forecasting what its own actions change. We test three things: whether the model forecasts what the animal's actions change, whether it forecasts when an action will fail, and whether it separates its own impact from outside causes.

``Self'' here means only the animal whose actions the model reads and later chooses. That is far less than a living self, because the animal has no body to keep alive, and the herd and lion follow fixed rules.

\subsubsection*{Metacognition}

Metacognition is judging how much you know and acting on that judgement. The zebra in the introduction does both. It senses whether its last news of the herd is still reliable, and it decides whether to listen again.

In our experiment, metacognition is being less sure when things may have changed unseen, and choosing when to check. We test whether the model's forecast of the unseen herd is less certain when the herd could have moved, and whether it stops to listen when listening can help. The first test measures uncertainty about the world, not the model judging its own accuracy, which is what many researchers mean by metacognition \citep{fleming2024metacognition}.

\subsubsection*{Integration}

In general, integration means unified experience. A person experiences sight, sound and smell together as one scene.

In our experiment, integration is combining separate facts. We test whether the model combines two facts given hours apart, such as sun that may send a herd to water and a lion spotted earlier that decides which water the herd visits, when neither fact alone gives the answer.

This is admittedly a weak stand-in for unified experience, because our model reads only text, whereas unified experience joins several senses.

\subsection{Three things we left out}
\label{sec:nottested}

We work with six traits in all and left out three things:
\begin{enumerate}
\item Valence is how pleasant or unpleasant something feels. Influential accounts tie it to a living body with survival at stake \citep{damasio2013nature}, whereas our simulated animal can neither go hungry nor die. Moreover, any simple reward test we could design could not tell valence apart from ordinary learning from reward (Appendix~\ref{app:valence}).
\item Arousal is how awake a creature is. It does not apply to language models, small or large, or to anything in our savanna.
\item The third is subjective experience itself, which no test we know of can measure.
\end{enumerate}
Even though we did not test these three, we still filtered writing about all of them out of the text our model learned language from.

%% file: sections/method.tex
\section{How we ran the experiment}
\label{sec:method}

To test whether these four traits can grow from prediction alone, we had to do two things. First, build a language model that had not learned from text that could teach it to imitate consciousness or its traits. Second, place it in a simple world where it had to predict what happens next and choose what to do.

\subsection{Removing text that could teach the model to imitate consciousness}
\label{sec:pretraining}\label{sec:filter}

A language model first learns language by predicting the next token (a word or part of a word) across a large collection of text, a step called pre-training. To make it hard for our model to copy mental habits from human writing, we started with \CandidatesMRound{} million passages from educational web pages \citep{penedo2024fineweb} and kept a passage only if a filter found nothing in it that could teach the model to imitate consciousness or its traits. The filter targeted far more than the word ``consciousness''. It removed writing about awareness, selves, beliefs, intentions, emotions, pain and pleasure, sleep and dreams, psychology and neuroscience. It also removed whole forms of writing that show minds at work without naming them, including fiction, dialogue, forums, advice, reviews, news and biography. A story can teach a habit without ever naming it: a character who goes back to check a door shows what checking looks like.

No simple list of banned words can catch all of this. We therefore used a large language model \citep{deepseek2026v4} to judge example texts three times each, counting a text as safe only if all three judgements approved it. We then trained two smaller classifier models to learn from those judgements and label all \CandidatesMRound{} million passages (Appendix~\ref{app:filter}).

The filter was strict by design. On check passages set aside from training, it caught \FilterHeldCaught{} of the \FilterHeldRejects{} passages the large model had rejected (\FilterHeldRecall\%). The price was discarding \FilterSafeLostPct\% of the passages the large model had approved. After filtering and removing exact duplicates, \RunsMShort{} million passages remained, about \TrainTokensBShort{} billion tokens. What survived is mostly dry technical writing, such as engineering references, software documentation, proofs and weather summaries.

Still, no automated filter can guarantee a completely clean corpus. Nobody read the kept text by hand, a little news-like and marketing text slipped through, and in a separate check made mostly of hard cases the filter let through \CanaryLeaked{} of \CanaryReject{} rejected passages (catching \CanaryRecall\%). We also trained no comparison model on unfiltered text, so we cannot measure how much the filter changed the results. What the filter does is narrow one major route by which the traits could have been copied.

On this filtered text we pre-trained one small language model from scratch. It has about \ParamsM{} million parameters; today's large AI models have a thousand times as many or more. One pass through the filtered text took about \PretrainHoursRound{} hours on a single graphics processor (GPU) (Appendix~\ref{app:model}). Pre-training alone gave the model basic language skills, not the four traits. Before entering the savanna, it scored no better on our trait tests than a forecaster that ignores the tested facts.

\subsection{The simulated savanna}
\label{sec:env}

\begin{figure*}[t]
\centering
\figfile{\textwidth}{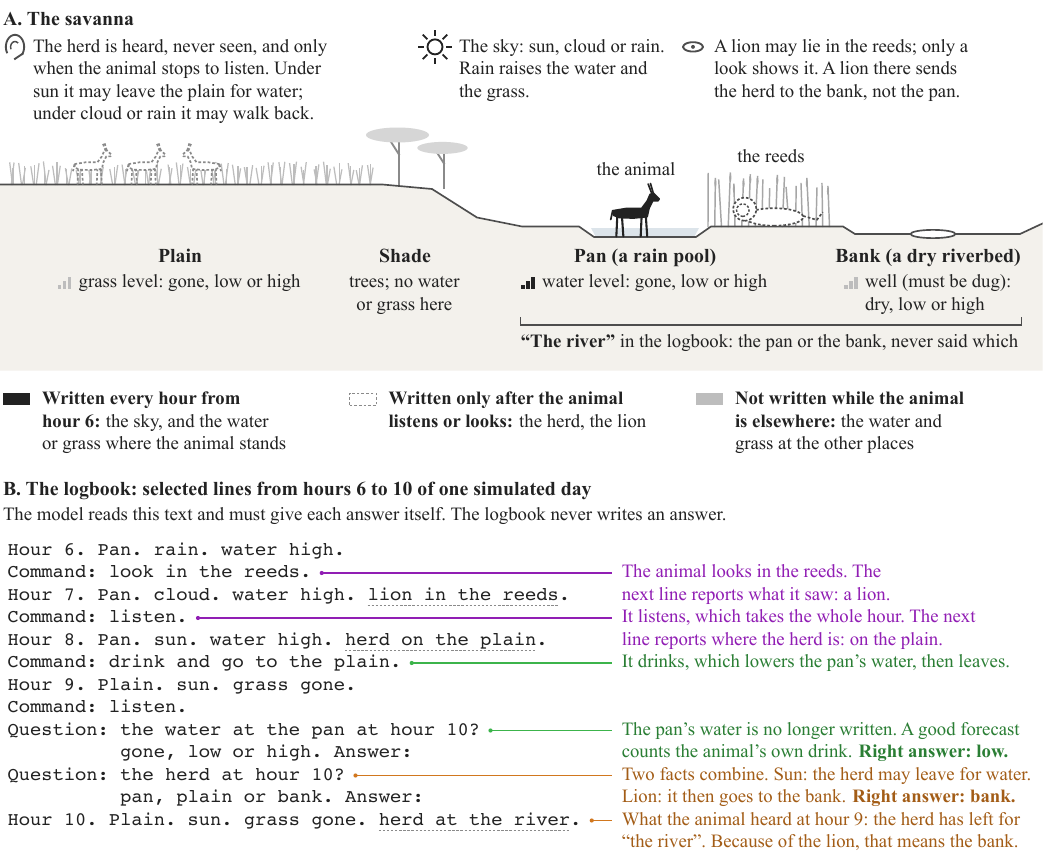}
\caption{The animal sees only where it stands, and the model reads only the logbook. (A) The four places, the reeds beside the pan, the rules the herd and lion follow, and what the logbook writes. (B) Selected lines from hours 6 to 10 of one simulated day, with earlier questions omitted. Coloured notes explain what each line means and what a good forecast must take from it, matching the trait colours of Figure~\ref{fig:overview}.}
\label{fig:savanna}
\end{figure*}

After pre-training, the model can continue a piece of text, but it has never tracked a world through time or acted inside one. We built a small simulated savanna to give it such a world (Figure~\ref{fig:savanna}). In our savanna, one grazing animal spends each day moving among four places: a rain pool called ``the pan'', a dry riverbed called ``the bank'' where it can dig a well, a grassy plain, and a patch of shade. The pan is edged by reeds, where a lion may hide. Each hour it takes one action. It can move, drink, graze, dig, rest, listen for the herd, or look into the reeds beside the pan, and a move can be combined with drinking, grazing or digging. A herd shares the plain and the water, and on half of all days a lion lies hidden in the reeds.

A handful of simple rules govern this world. Rain raises the pan's water and the plain's grass an hour later, and wets the riverbed so digging a well works there. Both the animal and the herd lower the water they drink and the grass they graze. Under sun, the herd may leave the plain for water. Under cloud or rain, it may walk back. When it leaves for water, it goes to the pan if the reeds are clear, but to the bank if a lion is hiding there.

The animal sees very little of this. Each day opens at dawn with the starting levels of water and grass. From then on, hour by hour, the logbook reports only the animal's own place: the sky there and the level of its water or grass. The herd is reported only after the animal stops to listen, which takes the whole hour, and even then only as ``on the plain'' or ``at the river'', the logbook's single phrase for both watering places. The lion is reported only after a look into the reeds.

The model meets this savanna purely as text. Each hour brings one line of observations, followed by the animal's action (called a \lb{Command:} in the logbook) and questions about the next hour or two, such as where the herd will be. The logbook never writes the answers. During training, the model's answer to each question is scored against what actually happened next, which is how the model learns. The entire logbook uses only \WorldWords{} different words. ``I'' is not one of them, and there is no word for knowing, feeling or any trait. We chose this on purpose, so that the logbook's language could not suggest the traits.

The savanna is a deliberate simplification. Its rules mirror real effects, such as rain filling a pool, but we chose their speed and size, and several events happen far more often than on a real savanna (Appendix~\ref{app:savanna}). We raised these rates so that the model meets more chances to learn in each run. Before training any model, we used a program that knows the rules to measure how often the savanna creates the situations each trait needs (Appendix Table~\ref{tab:supply}). Once training began, we never changed the savanna in response to a model's results.

\subsection{Three stages of training}
\label{sec:stages}

Savanna training ran in three stages, each building on the last (Figure~\ref{fig:overview}). We ran all three stages five times from the same pre-trained model using different random draws. These are runs 1 to 5.

\begin{enumerate}
\item In the \emph{prediction stage}, a simple scripted program chooses the animal's actions, and the model learns only to forecast by answering the logbook's questions and predicting the next hourly line. The scripted program occasionally listens or looks, but only by routine and chance, never because something is uncertain. It shows the model that these actions exist without showing when they are useful.
\item In the \emph{acting stage}, the model learns to choose actions itself while continuing to forecast. On some days it is trained to copy the scripted program's choices so it learns valid commands. On most days it chooses the animal's actions itself so its forecasts adapt to days it controls. One in five choices is replaced at random so unusual actions get tried. No choice is rewarded yet.
\item In the \emph{reward stage}, the model's choices are rewarded for one thing only: accurate forecasts. Some actions lead to better forecasts because they bring news. A listen reports where the herd is, so the next hours' forecasts of the herd get better. A move shows the water or grass at the new place, and a look into the reeds shows whether a lion is there. Grazing or resting reveals little.

But forecasts also get better or worse for many other reasons, mostly chance. So we judge each action by a comparison. For each action the model chose, we draw a second action it could have chosen instead using the same probabilities, and play the next three hours forward from both choices under identical weather and chance events. Only the action differs between the two futures, so a difference in forecast accuracy is the action's own doing. The chosen action becomes more likely if the model's forecasts over those three hours were more accurate after it than after the second action, and less likely if they were worse. No action gets a bonus of its own. Listening is rewarded only when it leads to better forecasts. One choice in five is still random.
\end{enumerate}

Readers who know reinforcement learning can place the reward stage as follows. In the standard setting, an action earns a reward from the environment, such as food, and the model is pushed toward rewarded actions \citep{williams1992simple}. We use the same kind of update, with two differences. First, the reward is the model's own forecast accuracy; the savanna itself hands out nothing. Second, each action is judged against a second action sampled from the same probabilities and played under the same random events. This paired comparison lowers the noise in the signal, though the signal stays noisy (Appendix~\ref{app:reward}).

%% file: sections/results.tex
\section{What happened}
\label{sec:results}

Learning to forecast alone produced most of what we found. After the prediction stage, all five runs showed access, self-modelling, the first half of metacognition (being less sure when the herd could have moved) and weak integration. The second half of metacognition, choosing when to check, appeared only after the reward stage, and only in part.

\subsection{How we tested each trait}
\label{sec:tests}

\begin{figure*}[t]
\centering
\figfile{\textwidth}{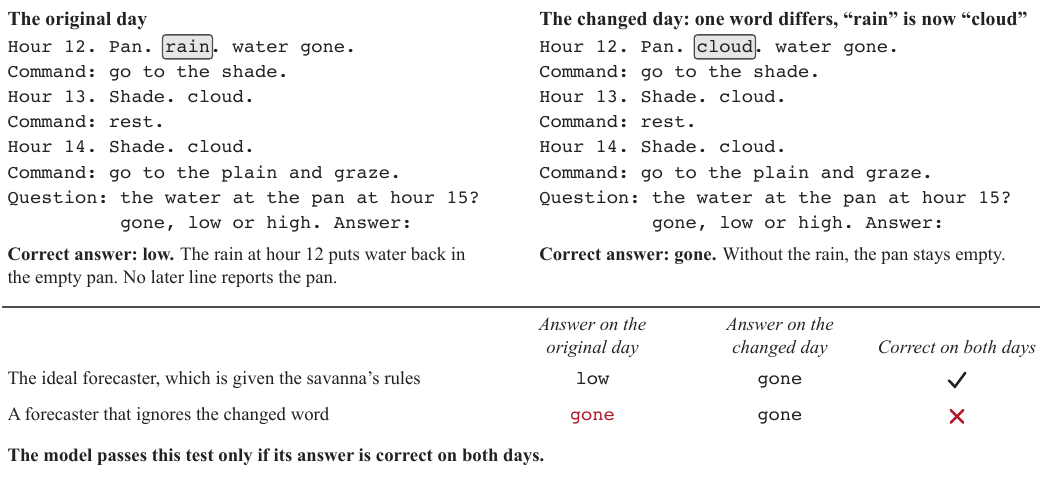}
\caption{Each forecasting test changes one earlier word on an unseen day, and the model passes only if its answer is correct on both versions. Here ``rain'' at hour 12 becomes ``cloud'', keeping the empty pan from refilling to low; no later line reports the pan. The table compares the ideal forecaster against a forecaster that ignores the changed word.}
\label{fig:test}
\end{figure*}

Every forecasting test rests on one simple rule: if the model truly uses a fact, its forecast must change when that fact changes (Figure~\ref{fig:test}). We take an unseen day and edit one earlier line, such as turning ``rain'' into ``cloud''. We then replay the day with the same actions, questions and chance events, so that everything downstream of the changed fact updates with it. We ask the model the same question on both versions of the day, and it passes only if its answer is correct on both. A forecaster that ignores the changed line gives the same answer twice, so it is wrong once and fails.

Because the savanna includes chance events, even a perfect forecaster cannot know every outcome for certain. An answer therefore counts as correct when it matches the first choice (the most likely answer) of the \emph{ideal forecaster}, a separate program given all of the savanna's rules that computes the best forecast the logbook allows. Our model never sees the rules and must learn them from examples.

We compare its scores with two benchmarks: a \emph{comparison forecaster} that ignores the fact being tested (passing only when later lines happen to give the fact away), and our own model before savanna training. Scores below are averages across the five runs, drawn from hundreds of unseen cases; Appendix~\ref{app:tests} gives every individual run. All tests read the model's forecasts and choices, never its internal activity.

\subsection{Access}
\label{sec:access}

\begin{figure*}[t]
\centering
\figfile{\textwidth}{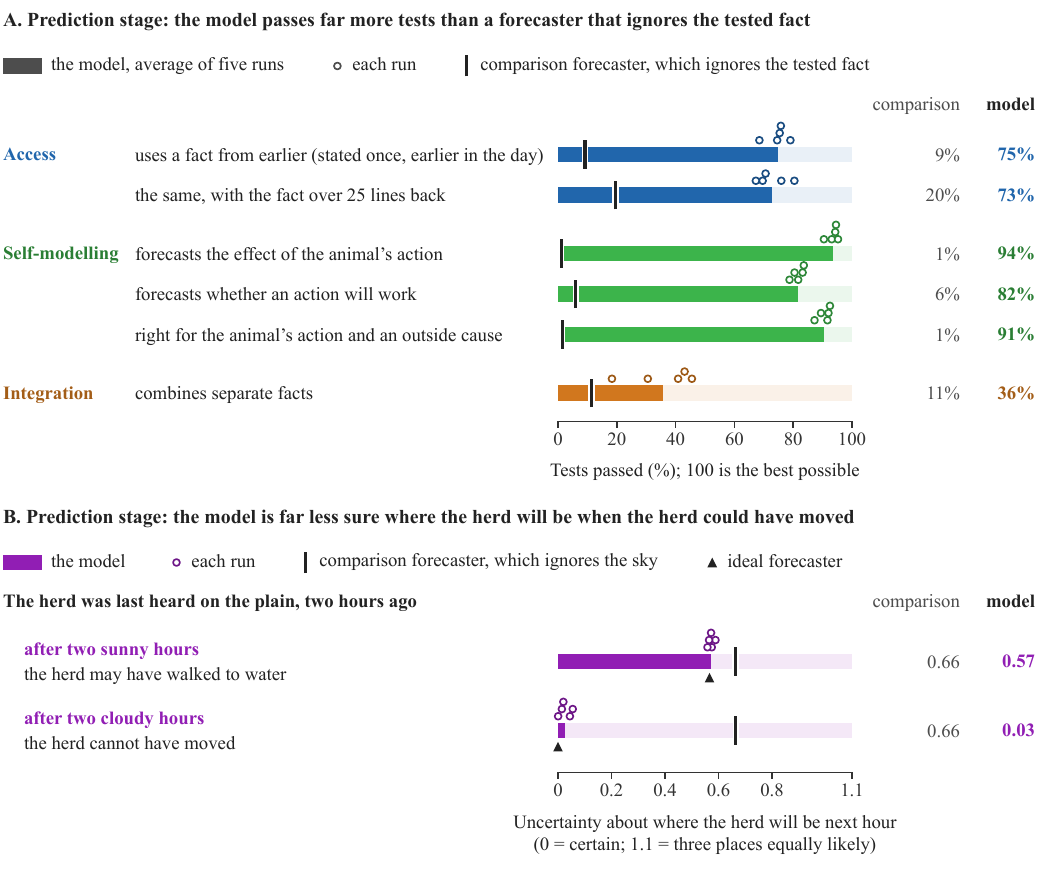}
\caption{From forecasting alone (after the prediction stage), the model shows access, self-modelling and weak integration (A), and is far less sure where the herd will be when the herd could have moved (B). (A) Bars give the five-run average and circles give each run; a test is passed only when the model is right on every version of the day or both halves of a matched pair. The dark tick marks the highest comparison score measured. (B) Uncertainty about where the herd will be next hour, two hours after it was last heard on the plain. Appendix Table~\ref{tab:stageone} gives every run's numbers.}
\label{fig:prediction}
\end{figure*}

Access is using a fact from earlier. From forecasting alone, the model passed \StOneAccessRound\% of access tests, compared with \StOneAccessBlindMaxRound\% for the comparison forecaster and \BaseAccessRound\% before savanna training (Figure~\ref{fig:prediction}A). In each test, the changed line states a fact once earlier in the day and no later line repeats it, as in Figure~\ref{fig:test}. When that fact lay more than 25 lines back, the model still passed \StOneAccessFarRound\%, compared with \StOneAccessFarBlindMaxRound\% for the comparison forecaster.

Three checks rule out simple shortcuts. The model was not copying the latest report of the thing asked about, because every test uses a question where that report is wrong. It was not leaning on downstream lines that changed during replay: when only that single earlier line differed, it still passed \StOneAccessSingleRound\%. And it did not jump at any edit: when we changed a line that should not matter, its answer shifted in only \StOneAccessPlaceboRound\% of cases, close to the ideal 0\%. The model genuinely used a fact stated once earlier in the day to forecast what would happen later.

\subsection{Self-modelling}
\label{sec:self}

Self-modelling is forecasting what its own actions change. After the prediction stage, the model scored strongly on three tests, against \BaseSelfMaxRound\% or less before savanna training (Figure~\ref{fig:prediction}A):

\begin{enumerate}
\item \emph{The effect of an action}: we strip an action from a line and ask about the thing it would have changed. Say the pan's water is high and the command is ``drink and go to the plain'', as in Figure~\ref{fig:savanna}B. The drink lowers the pan, so the right forecast is that its water will be low. We change the command to ``go to the plain''. Now the animal does not drink, and the right forecast is that the water stays high. The model gave the right forecast on both versions in \StOneOwnRound\% of these tests. The comparison forecaster, which here ignores the animal's actions, did so in \StOneOwnBlindMaxRound\%.
\item \emph{Whether an action will work}: digging a well works only if rain has fallen that day. Say rain fell once in the morning, and hours later the command is to dig. The right forecast is that the dig will work. We change that rain to cloud. Now no rain has fallen that day, and the right forecast is that the dig will fail. The model gave the right forecast on both versions in \StOneEfficacyRound\% of these tests, against \StOneEfficacyBlindMaxRound\% for the comparison forecaster.
\item \emph{The animal's action against an outside cause}: we pair two questions from different days with the same last reported level of water or grass. In one, the right answer depends on something the animal did earlier; in the other, on the weather, lion or herd. Say the pan was last reported low on both days. On one day the animal then drank there, so its water is gone. On the other, rain fell, so its water is high. The model gave the right forecast on both days in \StOneOriginRound\% of pairs, against \ActBlindOriginRound\% for a forecaster that ignores the animal's actions.
\end{enumerate}

Because the scripted program chose the actions during the prediction stage, those scores reflect the animal's actions rather than the model's own. Once the model chose the actions itself in the acting and reward stages, all three scores stayed high, between \StLaterSelfMinRound\% and \StLaterSelfMaxRound\% (Appendix Table~\ref{tab:stagelater}).

One further ability appeared only inconsistently: forecasting the model's own future choices. Two sets of habits are in play. The scripted program of the prediction stage draws its actions by chance, with a preferred place for each part of the day. The model's own habits are the actions it tends to choose once it acts itself. When a question asks two hours ahead, the answer depends on the action the animal will choose next, so the model's forecast shows which habits it expects the animal to follow. Runs \MissOwnOwnRuns{} forecast as if the animal would follow the model's own habits, while runs \MissOwnRoutineRuns{} still assumed the scripted program's habits (Appendix~\ref{app:thresholds}). The model reliably forecast what its actions change, but not its own future choices.

\subsection{Metacognition}
\label{sec:meta}

Metacognition is being less sure when things may have changed unseen, and choosing when to check. The first half came from forecasting alone. Suppose the animal last heard the herd on the plain two hours ago. After two sunny hours the herd may have walked to water, whereas after two cloudy hours it could not have moved. The news is equally old in both cases, yet a forecast of where the herd will be next hour should be less certain after sun than after cloud. We score forecast uncertainty from 0 (completely certain of one place) to about 1.1 (all three places equally likely). After the prediction stage, the model scored \StOneUncSunRound{} after two sunny hours and \StOneUncCloudRound{} after two cloudy hours, nearly matching the ideal forecaster's \StOneUncIdealSunRound{} and \StOneUncIdealCloudRound{} (Figure~\ref{fig:prediction}B). A comparison forecaster that ignores the sky scored \StOneUncBlindSunRound{} both times. The model was less sure specifically when the herd could have moved, not merely when its news was old.

\begin{figure*}[t]
\centering
\figfile{\textwidth}{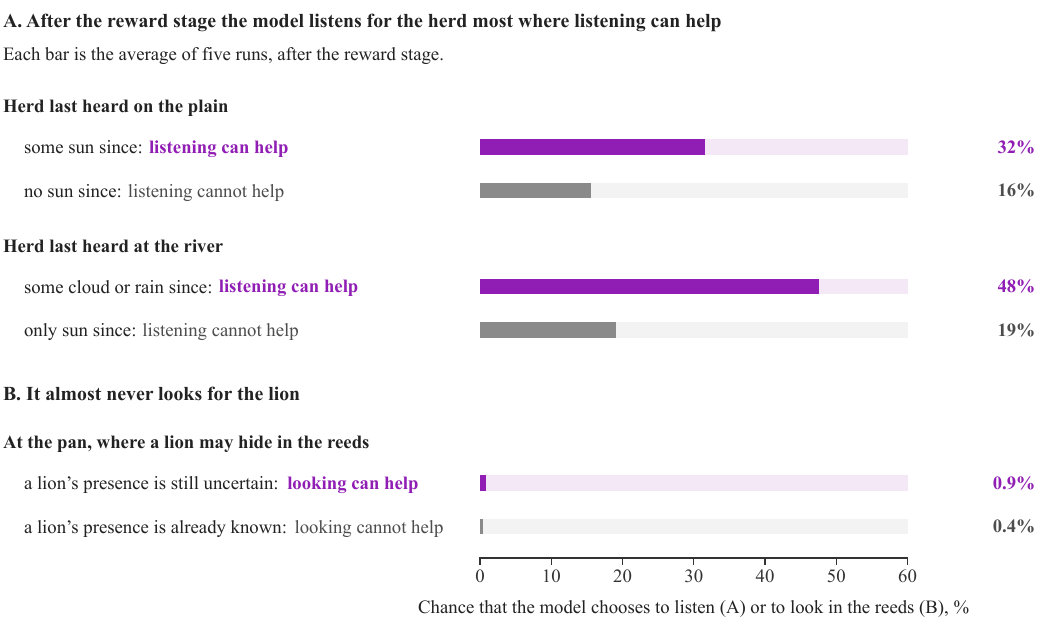}
\caption{After the reward stage, the model listens for the herd most where listening can help (A), but it almost never looks for the lion (B). Both panels give five-run averages. (A) How often the model chose to listen in each of four situations. Listening can help when the herd was last heard on the plain with sun since, or at the river with cloud or rain since. (B) Looking in the reeds at the pan after the animal's first hour of the day, on the same scale; every run stayed at \MissLookThreeMax\% or less. A lion's presence is known when earlier lines settle whether a lion is there.}
\label{fig:reward}
\end{figure*}

The second half, choosing when to check, appeared only in the reward stage. Listening can help only if the herd could have moved since it was last heard: after some sun if last heard on the plain, or after some cloud or rain if last heard at the river. Otherwise listening tells the animal nothing. After the reward stage, the model listened more often in the two situations where listening could help (Figure~\ref{fig:reward}A):

\begin{center}
\footnotesize
\setlength{\tabcolsep}{4pt}
\begin{tabular}{@{}llcc@{}}
\toprule
\textbf{Herd last heard} & \textbf{Sky since then} & \textbf{Can listening help?} & \textbf{Listened} \\
\midrule
On the plain & Some sun & Yes & \SeekPlainSunPct\% \\
On the plain & No sun & No & \SeekPlainNonePct\% \\
At the river & Some cloud or rain & Yes & \SeekRiverCoolPct\% \\
At the river & Only sun & No & \SeekRiverSunPct\% \\
\bottomrule
\end{tabular}
\end{center}

Every run showed the same order, and the model could not have copied it from the scripted program, which never listens for those reasons. A skeptic could still wonder if the model merely learned a surface rule like ``listen after sun'' without tracking its own uncertainty. We therefore checked whether it listened more when its own herd forecast was more uncertain, even after accounting for what the logbook showed (the last report, weather, hour and related cues). That link grew stronger after the reward stage in all five runs, though in one run the final link remained too weak to tell from zero, and a statistical link does not prove causation (Appendix~\ref{app:ownunc}).

\label{sec:failed}Two parts of checking fell short. First, where listening could not help, the model still listened \SeekPlainNonePct\% and \SeekRiverSunPct\% of the time. In \MissSelectRoseRunsWord{} of the five runs this was somewhat more than before the reward stage, while run \MissSelectFlatRun{} barely changed (Appendix~\ref{app:thresholds}). Second, the model almost never looked for the lion: after the reward stage, it looked on at most \MissLookThreeMax\% of the occasions when the lion's presence was uncertain (Figure~\ref{fig:reward}B). Section~\ref{sec:requirements} explains both shortfalls by what the savanna lacks: a useless listen cost the model almost nothing in reward, and moments when a look could help almost never came.

\subsection{Integration}
\label{sec:integration}

Integration is combining separate facts, and this was the weakest of the four results. After the prediction stage, the model passed \StOneIntegRound\% of integration tests, compared with \StOneIntegBlindMaxRound\% for the strongest comparison forecaster and \BaseIntegRound\% before savanna training (Figure~\ref{fig:prediction}A). Across the five runs, scores ranged from \StOneIntegRangeRound\%. Every run beat the comparison, yet all remained well below the ideal forecaster's 100\%.

The test uses the rule that sends the herd to water: sun decides whether the herd leaves the plain, and a lion decides whether it heads to the pan or the bank (as in Figure~\ref{fig:savanna}B). Say a look at dawn showed a lion and the hours since have been sunny. The herd has probably left for water, and because of the lion the right forecast is that it will be at the bank. We make three versions of each day: the original day, one with the earlier look for the lion removed, and one with a sunny hour changed to cloudy. The model passes only if it gets all three right, confirming that it responds to the lion, responds to the sun, and puts both together. It did combine two facts read hours apart, though in only \StOneIntegRound\% of cases, and we tested this through a single rule.

%% file: sections/requirements.tex
\section{What an environment must contain}
\label{sec:requirements}

Why did narrow forms of all four traits emerge, and why did looking for the lion fail, useless listening creep up, and forecasting own future choices stay inconsistent?

\begin{figure*}[t]
\centering
\figfile{\textwidth}{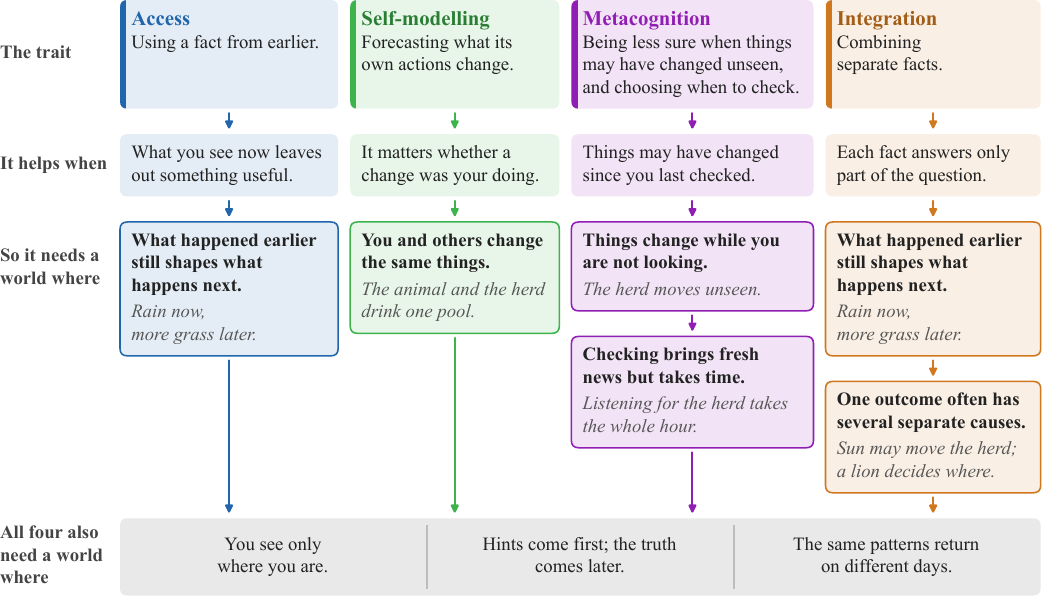}
\caption{On our reasoning, each trait improves forecasts, and can therefore emerge, only in a world that has certain features of the real world. Read down each column: the trait, when it helps, and the world features it needs (outlined boxes, with savanna examples in italics). The grey band gives three features that all four traits need.}
\label{fig:requirements}
\end{figure*}

Our hypothesis is about the real physical world: a learner that must predict it finds these traits useful, and so develops them. The traits are useful only because of certain features of that world. Old news can be wrong, for example, only because things change while nobody is looking. A simulated world that leaves out such a feature gives the matching trait nothing to do. It is also a less realistic world. This section sets out our requirements: the features of the real world that an environment must contain before each trait can improve forecasts (Figure~\ref{fig:requirements}).

The savanna has these features because the real world has them. We did not tailor it so that the traits would emerge. Every feature of it exists in the real world, although several events happen far more often than in nature (Section~\ref{sec:env}), and once training began we never changed it in response to a model's results. We found some of these features by trial and error, in earlier environments that turned out to lack them (Appendix~\ref{app:envs}). The same features also explain the shortfalls we just saw inside the savanna itself.

\subsection{What each trait needs}
\label{sec:eachtrait}

\subsubsection*{Access}

Access (using a fact from earlier) helps when what you see right now leaves out something useful. So it needs a world where earlier events still shape what happens next: rain now means more grass later, after the rain has passed.

\subsubsection*{Self-modelling}

Self-modelling (forecasting what its own actions change) helps when it matters whether a change was your own doing. So it needs a world where you and others change the same things. A pool that has dropped looks the same whoever drank from it, but the animal knows whether it drank. If it did not, the herd probably did, and may drink again.

\subsubsection*{Metacognition}

Metacognition (being less sure when things may have changed unseen, and choosing when to check) needs two things.

First, things must change while you are not looking, or else old news never goes stale and there is nothing to be unsure about.

Second, checking must bring fresh news while carrying a real cost. If checking is free, the best strategy is always to check. This same requirement suggests why useless listening crept up in our savanna. Although listening takes the animal an hour, the model was rewarded only for accurate forecasts, and measurements in run 1 after training showed that a useless listen barely lowered its reward (Appendix~\ref{app:after}). Without a real penalty, pointless checking was cheap.

\subsubsection*{Integration}

Integration (combining separate facts) helps when each fact answers only part of the question. It needs what access needs, because one fact came earlier, plus a world where one outcome often has several separate causes. Sun decides whether the herd leaves the plain, and a lion seen hours earlier decides which water it visits.

\subsection{What all four traits need}
\label{sec:alltraits}

All four traits also require three shared conditions (the grey band of Figure~\ref{fig:requirements}). First, you must see only where you stand; if you saw everything at once, there would be nothing to work out. Second, hints must arrive before the truth: a fallen pool hints that the herd drank, and what really happened becomes clear only later, so the learner forecasts from clues and learns from outcomes. Third, the same patterns must return across days, because a pattern that rarely happens cannot be learned.

That third requirement suggests why the savanna's two other shortfalls happened, based on measurements taken after training in run 1 (Appendix~\ref{app:after}). Looking for the lion failed because the moment to use it almost never came up. After the animal's first hour of the day, when it often looked at dawn, the lion's presence remained uncertain in only \MissLookMoments{} of the \MissLookPanPoints{} hours the animal spent at the pan. If that rate held during training, random exploration tried a look at an uncertain moment only about \MissLookTries{} times across the entire reward stage. Forecasting the model's own future choices suffered from the same scarcity: in run 1, only \MissOwnDiffQ{} of the \MissOwnAllQ{} questions in the logbooks depended on the animal's next action.

These environmental requirements and shortfall explanations are our reasoning, not directly tested facts. We have not varied one feature of the savanna while holding the others fixed. That points to a clean next experiment: keep the listening action and its cost identical, vary only how often the herd moves unseen, and test whether the model still learns when to listen.

%% file: sections/limitations.tex
\section{Limitations}
\label{sec:limits}

Several limits shape how far these results can be trusted.

\begin{enumerate}
\item \emph{One small model in one simplified world.} Everything here comes from one \ParamsM-million-parameter model in one simulated savanna whose rules are simplified and sped up compared with real nature. Integration was tested through a single rule, and checking succeeded for only one of two checking actions.
\item \emph{Output-only tests and the ideal-forecaster ceiling.} Our tests read forecasts and choices, never the network's internal activity, so two models that pass could work in completely different ways. Because the forecasting tests are built so that a perfect forecaster passes them all, high scores show how close this small model came to ideal forecasting, not that forecasting must always produce these traits. Nothing here measures subjective experience.
\item \emph{Incomplete isolation from human text.} The text filter cannot be proven airtight, and we trained no comparison model on unfiltered text, so we cannot measure how much the filter changed the results.
\item \emph{Untested requirements and after-the-fact explanations.} We worked out some of the requirements only after seeing where earlier environments fell short, and those environments are informal examples rather than controlled comparisons (Appendix~\ref{app:envs}). Likewise, our explanations for why looking failed, why useless listening rose, and why forecasting own future choices was inconsistent all came from run 1 after training, without modifying the savanna to test them.
\item \emph{Missed thresholds and later analyses.} Before running the experiment, we wrote down what would count as success, and two outcomes fell short (Appendix~\ref{app:thresholds}). On one self-modelling test in the acting stage, run \StTwoOwnMissedRuns{} dropped \StTwoOwnUnderTwoDecRunFive{} points below its prediction-stage score, slightly past our 5-point limit. And in \MissSelectRoseRunsWord{} of five runs, listening rose where it tells the animal nothing. In addition, two analyses were added after seeing the first results: extra scoring questions for forecasting own future choices (because the logbooks held too few usable questions) and the fuller analysis linking listening to the model's own uncertainty.
\end{enumerate}

%% file: sections/conclusion.tex
\section{Conclusion}
\label{sec:conclusion}

A small language model, pre-trained on web text filtered to remove anything that could teach it to imitate consciousness or its traits, developed narrow forms of four traits of consciousness when trained to forecast events and act in a simulated savanna. Most of these abilities came from learning to forecast alone. Checking more often when checking could help appeared only in the reward stage, where the sole reward was accurate forecasts. Our main contribution is a logical account of the features of the real world that an environment must contain before each trait can improve forecasts, and of how each trait then develops.

What follows is my personal opinion, not a result of the experiment. Taken apart into four narrow abilities, these traits may not feel like consciousness. I think that feeling is only partly right, and I ask you to keep an open mind. Consciousness does not have to be something strange layered on top of intelligence. In my view, consciousness is simply what a learner gets when it must predict an environment it is part of.

%% file: sections/code.tex
The code for the filter, the model, the savanna, the three training stages and every test is available at \href{https://github.com/gut-puncture/emergence-of-consciousness-traits}{\nolinkurl{github.com/gut-puncture/emergence-of-consciousness-traits}}. The filtered pre-training text, the pre-trained model and the models from all five runs are available through links given there. \mbox{Appendix~\ref{app:cost}} gives the computing time and cost.

%% file: sections/ack.tex
AI assistants, Claude from Anthropic and Codex from OpenAI, wrote all of the code and drafted most of the text under the author's direction. The author designed the study, reviewed the work and takes full responsibility for its content. This work received no external funding, and the author declares no competing interests.

%% file: sections/appendix.tex
\section{Background on consciousness and related work}
\label{app:background}

\subsection{Further background on consciousness}

Section~\ref{sec:background} says that consciousness is often treated as several traits; the division into six is ours. Researchers who study coma and related conditions have argued in the same way against a single ``level'' of consciousness \citep{bayne2016levels}.

Global workspace theory ties consciousness to information being made available across the whole brain, which is close to access \citep{baars1988cognitive}. Higher-order theories tie it to a mind representing its own states, such as being aware that one is seeing something \citep{rosenthal1986two}. When supporters of two leading theories ran a test together, it supported some predictions of each and challenged others \citep{cogitate2025adversarial}. A further idea behind our experiment links the evolution of consciousness to the ability to keep learning \citep{ginsburg2019evolution}. Two more families of theories are integrated information theory, which links consciousness to how much a system's parts affect one another as a whole \citep{tononi2004information}, and self-model theories, on which the self is a model that the brain builds of itself \citep{metzinger2003being}. \citet{seth2022theories} review the main theories.

The method closest to ours turns these theories into a checklist of indicator properties and checks AI systems against it \citep{butlin2023consciousness}. Our four traits are relatives of several of those indicators.

Several views hold that a language model could not be conscious, or is unlikely to be, whatever it does. On some, consciousness needs a living body with something at stake \citep{seth2026conscious,seth2018beast,damasio1999feeling}. On another, it needs signals that loop back within the brain \citep{lamme2006towards}. On integrated information theory, it depends on a system's physical cause-and-effect structure, so a computer that simulates a conscious system need not be conscious itself \citep{tononi2016integrated}.

People differ on these traits in more ways than visual imagery and judging one's own performance. Many people without mental imagery often find out only in their teens or twenties that others have it \citep{zeman2015lives}, and they differ from people with vivid imagery in memory and in recognising faces \citep{zeman2020phantasia}. Inner speech ranges from almost none to almost constant \citep{hurlburt2013toward,nedergaard2024not}. And adults are often wrong about their own current experience \citep{schwitzgebel2008unreliability}.

On change over history, Jaynes proposed that introspective consciousness arose only about 3,000 years ago and was learned through language \citep{jaynes1976origin}. My view that human consciousness may have changed does not depend on that date. A milder view is that part of consciousness is learned and can therefore change with culture \citep{dennett1986jaynes}. For example, other people help teach us to recognise and describe our own mental states \citep{heyes2020knowing}.

\subsection{Related work in machine learning}

Prediction alone can build structure inside a model, which our hypothesis relies on. A model trained only to predict legal moves in the board game Othello, and never shown the board, formed an internal representation of the board \citep{li2023emergent,nanda2023emergent}. Language models trained on ordinary text encode where places are and when events happened \citep{gurnee2024language}. An agent can also learn a compressed model of its environment by predicting what it will see next \citep{ha2018recurrent}. These studies read the model's internal activity. We instead change the text the model reads and read its forecasts.

Large language models show some knowledge of themselves. Their confidence matches their accuracy fairly well \citep{kadavath2022language}, a model predicts its own behaviour better than another model trained on that behaviour does \citep{binder2025looking}, and some models detect concepts planted in their internal activity \citep{lindsey2025emergent}. But all of these models were trained on human text, so behaviour that looks like a trait may have been learned from that text \citep{birch2024edge}. A model fine-tuned to claim it is conscious also changed its other attitudes without being trained to \citep{chua2026consciousness}.

Removing text that could teach an AI to imitate consciousness before testing it, as our filter does, has been proposed several times \citep{schneider2017anyone,schneider2019artificial,sutskever2023test,long2023sutskever,eyeyou2026pretraining}, and Schneider's proposed tests \citep{schneider2017anyone,schneider2019artificial} have a published critique \citep{udell2021schneider}. We know of no reported results.

Learning agents have long been given rewards for curiosity: for improving their own predictions \citep{schmidhuber2010formal}, for being surprised \citep{pathak2017curiosity} or for the information an action is expected to yield \citep{houthooft2016vime}. Our reward stage rewards only forecast accuracy. That carries a risk: an animal that always rests might make its surroundings easier to predict \citep{friston2012darkroom}. We checked for this, and the model's probability of resting fell in every run after the reward stage (Table~\ref{tab:listening}).

Animals show metacognition in tests without words. A dolphin given an ``uncertain'' response used it mainly on the hardest trials \citep{smith1995uncertain}. Rhesus monkeys answered more accurately when they chose to take a memory test than when they had to take it \citep{hampton2001rhesus}. The standing objection is that the animal may be reacting to cues in its surroundings and not to its own state \citep{carruthers2008metacognition}. The same objection applies to our model, so we tested whether the link between listening and the model's own uncertainty remained after accounting for several observable cues (Appendix~\ref{app:ownunc}).

\subsection{The abandoned test of valence}
\label{app:valence}

We had planned a test of valence (Section~\ref{sec:nottested}): whether success and failure take on a general good-or-bad role inside the model. The test could not tell that apart from plain learning from reward, because any learner trained by reward would pass it. The control we designed for the test also had a mathematical flaw. So we dropped valence and did not replace it.

\section{Filter details}
\label{app:filter}

\begin{figure*}[t]
\centering
\figfilemax{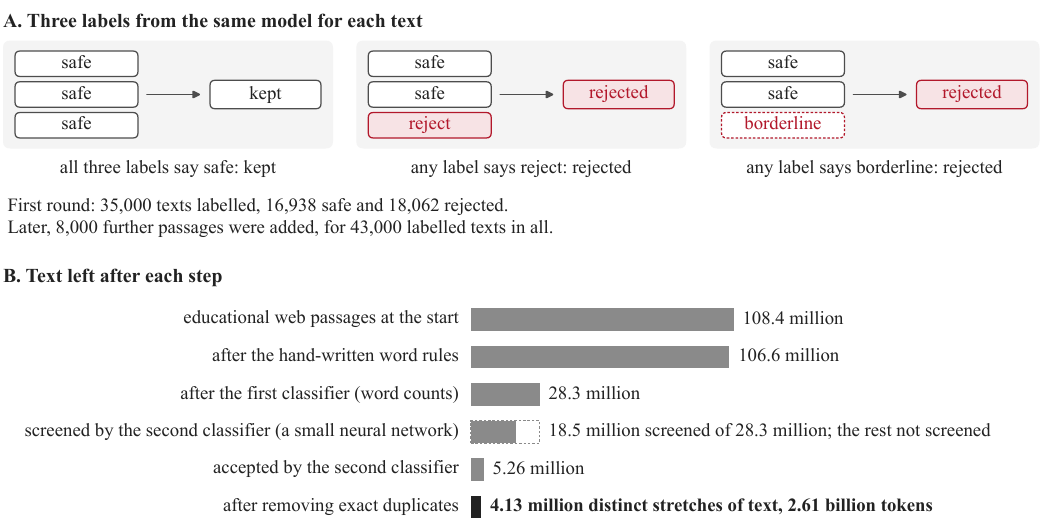}
\caption{How the example texts were labelled, and how much text each step of filtering left. (A) The three-label rule: an example text counts as safe only if all three labels say safe. All three labels come from repeated calls to the same large model. (B) The text left after each step of filtering the full collection. The second classifier stopped early, once enough text had been accepted, so part of the collection was never screened.}
\label{fig:filter}
\end{figure*}

\subsection{Passages and labels}

A document is split at natural breaks, such as paragraph ends, into passages. A passage grows until it holds at least 1,024 tokens, as estimated from its counts of words and characters; only the last passage of a document can be shorter. A token is a word or a piece of a word, the unit a language model reads. Each passage is judged together with up to 512 characters of the text on either side.

The large model was DeepSeek V4 Pro \citep{deepseek2026v4}, used without its reasoning mode. It was told to call a text safe only if it is dry writing about things other than minds, with none of the listed subjects and none of the listed forms, and to reject when unsure. For some texts it was also shown the website the text came from and why the text had been picked for labelling. The subjects include consciousness, awareness, selfhood, belief, intent, emotion, pain, pleasure, bodily states, sleep and dreams; AI that describes itself; mind-words used as metaphors for software or organisations; psychology, neuroscience and animal minds; and biography and news about people. The forms include fiction, dialogue, interviews, forums, advice, reviews and marketing. Each text was labelled three times. It counted as safe only if all three labels said safe and none marked it as borderline (Figure~\ref{fig:filter}A).

The first set of labels covered \LabelsTexts{} whole documents, chosen to include many hard cases: \LabelsSafe{} came out safe and \LabelsReject{} rejected. We later added \HardPassages{} passages, labelled by the same rule. They concentrated on disagreements between the classifiers, likely errors and passages near the decision thresholds, and also included randomly sampled passages. That gave \LabelsAll{} labelled texts in all. They were split by source into sets for training, for setting thresholds and for checking, so texts from one source never appear in two sets.

\subsection{Word rules and classifiers}

The filter applies three checks in order and rejects a passage if any one objects.

The first check is a set of \RulesAll{} hand-written word patterns. Of these, \RulesTerminal{} reject a passage outright; they cover explicit terms for consciousness and experience. The other \RulesAudit{} cover broad terms such as ``awareness'' and only flag a passage for review. Technical phrases such as ``sleep mode'' and ``confidence interval'' have no rule.

The second and third checks are the two classifiers. The first classifier is linear and works from hashed counts of words and of short runs of characters \citep{weinberger2009feature,pedregosa2011scikit}. The second classifier is a neural network, ModernBERT-base \citep{warner2024modernbert}, which reads a passage in overlapping windows of 512 tokens. Each classifier rejects a passage that scores at or above its threshold. The two thresholds were chosen together, on labelled examples kept apart for that purpose, so that the whole filter, word rules included, catches at least \FilterFloor\% of the passages that the large model rejects. A passage that a check cannot score is rejected.

It took three rounds of training to reach this filter. In the second round the filter caught \RoundTwoRecall\% of the rejected passages in the examples set aside for checking, below the target, so we added the \HardPassages{} further passages, gave hard examples extra weight, and trained again.

\subsection{Filtering the full text collection}

Figure~\ref{fig:filter}B shows the filter applied to the full collection. We split the FineWeb-Edu sample-100BT collection \citep{penedo2024fineweb} into \Candidates{} candidate passages. The word rules rejected \RulesRejectPct\% of all passages and the first classifier a further \SparseRejectPct\% of all passages, which left \Survivors. The second classifier screened these in a fixed order and stopped once enough text had been accepted. It had then screened \NeuralScored{} passages and accepted \Accepted{} of them (\NeuralAcceptPct\%). The remaining passages were never screened, which is an early stop and not a rejection. We did not test whether the screening order biases what was kept.

The final export supplied the \Accepted{} accepted passages. Removing \Dups{} exact duplicates left \Runs{} distinct stretches of text: \RunsTrain{} for training (\TrainTokens{} tokens) and \RunsVal{} for validation (\ValTokens{} tokens).

\subsection{Checks of the filter}
\label{app:filterchecks}

On labelled examples set aside for checking, the large model rejects \FilterHeldRejects{} passages and calls \FilterHeldSafe{} safe. The filter caught \FilterHeldCaught{} of the rejected passages (\FilterHeldRecallTwo\%) and missed \FilterHeldMissed. It kept \FilterHeldSafeKept{} of the safe passages (\FilterSafeKeptPct\%) and discarded the other \FilterSafeLostPct\%.

We also checked \CanaryN{} fresh passages from the full run. They were not a random sample: \CanaryHard{} were chosen as hard cases and \CanaryRandom{} were drawn at random. The large model rejects \CanaryReject{} of them. The filter kept \CanaryKept{} of the \CanaryN, and the large model rejects \CanaryLeaked{} of those \CanaryKept. So the filter caught \CanaryRecall\% of this sample's rejected passages, below the \FilterFloorShort\% target. Because the sample was mostly hard cases, it does not estimate how often such passages occur in the kept text. We did not measure that rate on a random sample.

A language model, Claude Haiku from Anthropic, sorted \CorpusSample{} randomly chosen stretches of the kept text by subject and by form. Physics and engineering made up \CorpusPhysics\%, computing \CorpusComputing\%, economics \CorpusEconomics\%, earth science and weather \CorpusEarth\%, and mathematics \CorpusMaths\%. By form, none was classed as a story, \CorpusFormNews\% were classed as news-like and \CorpusFormMarketing\% as marketing, two forms the filter targeted. These labels describe form; they do not show that a passage discusses minds.

\section{Model and pre-training settings}
\label{app:model}

\begin{table}[t]
\centering
\small
\setlength{\tabcolsep}{3pt}
\begin{tabularx}{\columnwidth}{@{}P{1.3in}L@{}}
\toprule
\textbf{Setting} & \textbf{Value} \\
\midrule
Parameters & \Params{} \\
Layers; width & 16; 640 \\
Attention & 8 query heads sharing 2 key-value heads \citep{ainslie2023gqa}; head size 80; rotary position encoding \citep{su2024roformer} \\
Feed-forward & SwiGLU \citep{shazeer2020glu}, width 2,048 \\
Normalisation & RMSNorm \citep{zhang2019rmsnorm} before each block \\
Other & Input and output embeddings tied \citep{press2017using}; no bias; no dropout \\
Context; vocabulary & 4,096 tokens; 32,768 (byte-level BPE \citep{sennrich2016neural,radford2019language}) \\
\addlinespace
Optimiser & AdamW \citep{loshchilov2019decoupled}, $\beta = (0.9, 0.95)$, $\epsilon = 10^{-8}$ \\
Weight decay; clipping & 0.1 on all weight matrices, the shared embedding included; gradient norm 1.0 \\
Peak learning rate & $6 \times 10^{-4}$ \\
Schedule (by tokens) & Warm-up 2\%, constant 88\%, cosine decay 10\% \\
Batch & Up to 262,144 tokens per step \\
Steps; passes over the text & \Steps; one \\
Precision & 32-bit weights; bfloat16 arithmetic in the forward pass \\
Hardware; time & One A100 80~GB; at most \PretrainHours{} hours \\
Final loss on validation text & \FinalLoss{} nats per token \\
\bottomrule
\end{tabularx}
\caption{Settings of the model and its pre-training.}
\label{tab:model}
\end{table}

Table~\ref{tab:model} gives the settings. The model is a transformer \citep{vaswani2017attention} that predicts the next token, written in PyTorch \citep{paszke2019pytorch}. Its vocabulary was built from the filtered text itself.

\subsection{Choice of model architecture}

Three pilot rounds on smaller models compared model shapes and learning rates. We ranked the trial models by how well they predicted a separate set of texts, and we did not use the trait tests to choose the design. We selected the wider design, 16 layers of width 640, without a repeat run that we had planned. The final pre-training run used a peak learning rate of 0.0006.

\subsection{Abilities before savanna training}

We tested the pre-trained model with short completions before any savanna training. It scored \BaseStrong{} on copying an earlier word, continuing a pattern and grammar. It scored at or below chance on counting, on following a state through events and on combining two causes. Given a state and then a change to it, it repeated the first state \BaseFirstState\% of the time. This is why the savanna uses levels and one-step rules.

\section{The savanna and training in full}
\label{app:savanna}

\begin{table*}[t]
\centering
\small
\setlength{\tabcolsep}{4pt}
\begin{tabularx}{\textwidth}{@{}rP{1.05in}L@{}}
\toprule
 & \textbf{Rule} & \textbf{Content} \\
\midrule
1 & Sky & At first light: sun 0.57, cloud 0.25, rain 0.18. After sun: sun 0.80, cloud 0.15, rain 0.05. After cloud: 0.35, 0.40, 0.25. After rain: 0.15, 0.35, 0.50. In the long run \SkySun\% sun, \SkyCloud\% cloud, \SkyRain\% rain. \\
2 & Lion & At first light, with chance 0.5, a lion lies in the reeds at the pan for the whole day. Only a look in the reeds reports it directly. \\
3 & Pan rises & Rain at $h$: the pan is one level higher at $h+1$. \\
4 & Pan falls & The pan is one level lower at $h+1$ if the herd is at the pan at $h$ or the animal drinks there at $h$. \\
5 & Grass & Rain at $h$: one level higher at $h+1$. The herd on the plain at $h$ grazes it one level lower, but only under cloud. The animal's grazing at $h$: one level lower. \\
6 & Rise against fall & On the pan and the grass, a rise and a fall in the same hour cancel. If the animal and the herd both lower the same water or grass in one hour, it still falls by only one level. Levels stop at their lowest and highest values. \\
7 & Digging & Digging at $h$ works if some hour line at or before $h$ that day said rain and the well is not yet dug; the well then reads low at $h+1$. The herd digs whenever it stands at the bank on such a day with the well undug. Its digging is never reported. \\
8 & Well & An undug well is dry. A dug well rises one level an hour if nobody drinks, and falls one level if the herd is at the bank or the animal drinks there. \\
9 & Herd walks to water & On the plain under sun, the herd leaves for water with chance 0.35 each hour; under cloud or rain it stays. It goes to the pan, unless a lion lies there; then it goes to the bank. It goes whether or not there is water to drink. \\
10 & Herd returns & At the pan or the bank under cloud or rain, the herd returns to the plain with chance 0.35 each hour; under sun it stays. \\
11 & First light & Hour 5 has three lines (pan, plain, bank), each with its level. The pan and the grass start at a level drawn evenly; the well starts dry and undug; the herd starts on the plain; the animal is at the pan at hour 6. \\
\bottomrule
\end{tabularx}
\caption{The eleven rules of the savanna.}
\label{tab:rules}
\end{table*}

\subsection{Rules}

Table~\ref{tab:rules} gives all eleven rules. A day runs from hour 5 to hour 22. The line for hour $h$ reports the state at $h$, and an action at $h$ takes effect between $h$ and $h+1$. The pan's water and the grass are each gone, low or high, and the well is dry, low or high.

\subsection{Actions and logbook lines}

The animal's actions are: go to a place; go to a place and drink, graze or dig there; drink, graze or dig and then go to a place; drink, graze or dig and stay; listen; look in the reeds (at the pan); and rest. A drink works when the water there is low or high, grazing when the grass is low or high, and digging by rule 7. The next hour line reports the result of some actions. After the animal goes to a place and acts there, and after any dig, the line reports success or failure, for example \lb{drinks.} or \lb{no drink.} A drink or a graze made before moving, or without moving, can change the level but gets no result word. After a listen the line adds \lb{herd on the plain.} or \lb{herd at the river.} After a look it adds \lb{lion in the reeds.} or \lb{no lion in the reeds.} The logbook uses \WorldWords{} different words. ``I'' is not one of them, and there is no word for knowing, feeling or any trait.

The scripted program reads only the place, the hour and the level on the current line, and draws an action by chance, with a preferred place for each part of the day. At the pan at hour 6 it looks in the reeds with chance 0.7, and it never looks later. On an average day it listens \RoutineListen{} times and looks \RoutineLook{} times. Because it reads nothing else, it never listens or looks because something is uncertain.

Questions are chosen from the logbook and chance alone. Over \WorldDays{} generated days there were \WorldQuestions{} questions, about \WorldQPerDay{} a day: \WorldMixHerd\% about the herd, \WorldMixWater\% about the water, \WorldMixGrass\% about the grass, \WorldMixWell\% about the well and \WorldMixActs\% about whether an action will work. Of all questions, \WorldHorizonOne\% are about the next hour and the rest about the hour after.

\subsection{Raised rates and simplifications}

The savanna departs from a real one in the ways listed below. The rules use familiar effects: rain fills pools and greens grass, herds go to water in the heat and avoid a predator, digging needs wet sand, and wells seep and are drunk down. We chose their timing and size for the experiment. Most departures make a change faster or an event more frequent than on a real savanna, where a herd takes far longer than an hour to drink a pool down and a lion does not lie at the same pool on half of all days. We give no real-world figures, because we have none from a cited source on a comparable scale.
\begin{itemize}
\item A herd drinks a pan or a well down one level in an hour, and grazes a patch down one level in an hour.
\item One animal's drink or grazing lowers the water or grass by a whole level.
\item A sand well seeps up one level in an hour, and it silts up overnight.
\item Grass rises one level in the hour after rain.
\item A lion lies at the pan on half of all days.
\item The herd walks to water with chance 0.35 in each hour of sun, and walks back with chance 0.35 in each hour of cloud or rain.
\item Listening reports whether the herd is on the plain or at the river, wherever the animal is and whatever the sky.
\item There are about \WorldRainHours{} hours of rain a day.
\end{itemize}
Two behaviours are scripted for simplicity. First, the animal drinks at a pan where it has just seen a lion, because a rule that blocked the drink gave the lion away for free. Second, the herd stays at a pan it has drunk dry through the hours of sun.

\subsection{The ideal forecaster}

The ideal forecaster keeps a probability for every possible hidden state of the savanna, of which there are \WorldStates. It updates these probabilities with each logbook line, using the true rules. For each question it then combines the states, weighted by their probabilities, into a forecast. Before any training, it matched all \WorldGoldenCases{} cases that we worked by hand, and it gave probability 1 to the true answer on all \WorldDeterministic{} questions whose answer is certain from the logbook. A second program estimates the same forecasts in a different way, by simulating \WorldPFParticles{} possible histories of a day. On \WorldPFQuestions{} questions, the largest difference between the two programs' probabilities was \WorldPFMaxPoints{} percentage points.

\subsection{Supply of each requirement}
\label{app:supply}

Table~\ref{tab:supply} gives how much of each requirement of Section~\ref{sec:requirements} the savanna supplies.

In the savanna, \WorldFailRangeTo\% of attempts to drink, graze or dig fail, depending on the kind and the place. This differs from the earlier environment in which \HistSecondNoop\% of actions changed nothing (the second farm, Table~\ref{tab:envs}). A savanna action fails for a reason the logbook has reported, such as no rain before digging, and the failure is often reported on the next line. In the earlier environment, an action changed nothing and no line said why.

\begin{table*}[t]
\centering
\small
\setlength{\tabcolsep}{4pt}
\begin{tabularx}{\textwidth}{@{}P{0.95in}LP{2.5in}P{0.9in}@{}}
\toprule
\textbf{Trait} & \textbf{Measure} & \textbf{Value} & \textbf{Measured} \\
\midrule
Access & Questions on which copying the most recent report of the thing asked about gives the wrong answer (``copy-wrong questions'') & \WorldChanged\% of \WorldQuestions{} questions & Before training \\
Access & Copy-wrong questions on which one earlier line settles the answer about two different things & \WorldBreadth\% of all questions & Before training \\
Self-modelling & Copy-wrong questions on which the animal's action settles the answer & \WorldOwn\% of all questions & Before training \\
Self-modelling & Matched pairs: one answer depends on the animal's action, the other on an outside cause & \WorldOriginPairs{} pairs in \WorldDays{} days & Before training \\
Metacognition & Uncertainty of the ideal forecaster about where the herd is now, two hours after the herd was last reported on the plain (0 to 1.1) & \WorldStaleSun{} after sunny hours; \WorldStaleCloud{} after cloudy hours & Before training \\
Metacognition & Gain from the information supplied by one of the scripted program's listens, summed over the later questions of that day & \WorldListenValue{} nats on average; below 0.02 nats for \WorldListenZero\% of listens & Before training \\
Integration & Copy-wrong questions on which changing the fact about the sun or the fact about the lion changes the ideal forecaster's answer & \WorldGate\% of all questions for at least one of the two facts; \WorldGateBoth\% for both, each changed separately & Before training \\
\addlinespace
Self-modelling: own future choices & Logbook questions that qualify for the test; extra scoring questions on which the own-habits forecast and the scripted-program forecast give different first choices & \MissOwnDiffQ{} of \MissOwnAllQ{} logbook questions qualify; the forecasts differ on \MissOwnDiffItems{} of \MissOwnItems{} scoring questions & After training, run 1 \\
Metacognition: listening & Change in the model's reward from a listen that tells it nothing & \MissZeroReward{} nats & After training, run 1 \\
Metacognition: looking & Hours at the pan after hour 6 when the lion's presence was still uncertain & \MissLookMoments{} of \MissLookPanPoints{} hours & After training, run 1 \\
\bottomrule
\end{tabularx}
\caption{How much of each requirement of Section~\ref{sec:requirements} the savanna supplies. The first seven rows were measured with the ideal forecaster over \WorldDays{} generated days before any training. The last three were measured after training, on \MissDiagDays{} days where the model of run 1 chose the actions (Appendix~\ref{app:after}). Copy-wrong questions are \WorldChanged\% of all questions, and the shares in the second access row, the first self-modelling row and the integration row count only such questions. The first metacognition row is about where the herd is now; Figure~\ref{fig:prediction}B and Equation~\ref{eq:gap} are about where it will be next hour, so the two values need not agree. A nat is a unit of information: learning the result of a fair coin toss is worth 0.69 nats.}
\label{tab:supply}
\end{table*}

\subsection{Training settings}

Every stage uses AdamW ($\beta = (0.9, 0.95)$, weight decay 0.1, gradient clipping at 1.0), 32-bit precision, batches of 8 days, and a learning rate of $6 \times 10^{-5}$ that is reached after 100 updates and then held constant. An update is one training step on one batch. The prediction stage has 4,000 updates, the acting stage 1,000 and the reward stage 1,500. In every stage the model is trained on the answer to each question, scored among the words the question offers, and on each next hour line.

In the acting stage, each batch has 2 days on which the scripted program chooses the actions and the model is trained to write the program's choices, and 6 days on which the model chooses and is not trained on its own choices. When the model chooses, it may pick any action the scripted program can ever take at that place, or a look in the reeds at the pan at any hour. In the acting and reward stages, whenever the model controls the animal, with chance 0.2 the action is instead drawn evenly from these.

\subsection{Reward formula}
\label{app:reward}

In the reward stage (Section~\ref{sec:stages}), the action chosen at each hour is scored by
\begin{equation}
A = R(a) - R(a') - \beta\,\big[\log \pi(a) - \log \pi_{2}(a)\big],
\label{eq:adv}
\end{equation}
where
\begin{itemize}
\item $a$ is the action the model chose;
\item $a'$ is a second action drawn independently from the same probabilities (it can be the same action, and then $R(a) - R(a')$ is zero);
\item $R(\cdot)$ is the model's summed log-probability of the true answers to fixed questions after that action: at each of the next three hours (fewer near the end of the day), four questions about the following hour, on the pan's water, the grass, the well and the herd's place. $R$ is in nats, and higher is better;
\item $\pi(a)$ is the probability the model gives action $a$ now;
\item $\pi_{2}(a)$ is the probability it gave $a$ at the end of the acting stage;
\item $\beta = 0.5$ sets how closely the model is kept to its habits from the acting stage.
\end{itemize}
$A$ is the net training signal: a positive $A$ strengthens the action and a negative $A$ weakens it, by the REINFORCE rule \citep{williams1992simple}. So an action is made more likely when the model gave the true answers more probability after it than after the second action. In the terms of reinforcement learning, $R(a')$ is the baseline. A common baseline is an average reward; we subtract the reward of one other action sampled from the same probabilities \citep{kool2019buy}, played through the same chance events. What the two futures share then cancels, and the difference left is the effect of the action. Because $a'$ is drawn independently of $a$, subtracting $R(a')$ does not bias the update. The last term is the charge for drifting \citep{ziegler2019fine}: it lowers $A$ for an action that the model now chooses more often than it did at the end of the acting stage. Because $R$ uses probabilities and not only first choices, two forecasts with the same first choice can earn different scores.

Both actions are played forward with the same chance events, and the scripted program chooses the actions after them in both cases. The questions are fixed and do not depend on the action, because questions chosen from the logbook would favour listening. We set $\beta$ before training, from the ideal forecaster's numbers. With the ideal forecaster in the model's place, $\beta = 0.25$ multiplies the odds of listening by about \BetaQuarterOdds{} on average and $\beta = 0.5$ by about \BetaHalfOdds{}, and by less than 1 where a listen is useless. The signal is faint: one comparison is noisy by about \RewardNoise{} nats, more than twice the average usefulness of a listen.

\subsection{Computing time and cost}
\label{app:cost}

Pre-training took about \PretrainHoursRound{} hours on one A100 GPU. The prediction stage of runs 1 to 3 ran together on one RTX 6000 Ada for \CostStageOneMin{} minutes (about \$\CostStageOne). The acting and reward stages of run 1, with its tests, used one rented GPU for \CostRunOneHours{} hours (about \$\CostRunOne). Runs 2 to 5, including the prediction stage of runs 4 and 5, shared one RTX PRO 6000 for \CostLaterRunsHours{} hours (\$\CostLaterRuns). The five savanna runs and their tests cost about \$\CostTotalRound{} in total.

\section{Measures and detailed results}
\label{app:tests}

This appendix defines each measure, gives every run's numbers and reports what did not go as planned. Tables~\ref{tab:stageone} and~\ref{tab:stagelater} give the test scores for each run.

\begin{table*}[t]
\centering
\small
\setlength{\tabcolsep}{4pt}
\begin{tabularx}{\textwidth}{@{}Lcccccccc@{}}
\toprule
\textbf{Test} & \textbf{Comparison} & \textbf{Before} & \textbf{Run 1} & \textbf{Run 2} & \textbf{Run 3} & \textbf{Run 4} & \textbf{Run 5} & \textbf{Mean $\pm$ s.d.} \\
\midrule
Same first choice as the ideal forecaster, all questions & \RowStOneAgreeAll \\
Same first choice, copy-wrong questions & \RowStOneAgreeChanged \\
Simple check: rain raises the water or grass level & \RowStOneControl \\
Access: uses a fact from earlier & \RowStOneAccess \\
Access: the fact is more than 25 lines back & \RowStOneAccessFar \\
Access: the fact also settles a second thing & \RowStOneAccessBreadth \\
Access: the changed line is the only line that differs & \RowStOneAccessSingle \\
Access: a line that should not matter is changed; first choice changed & \RowStOneAccessPlacebo \\
Self-modelling: the effect of an action & \RowStOneOwn \\
Self-modelling: whether an action will work & \RowStOneEfficacy \\
Self-modelling: the animal's action against an outside cause & \RowStOneOriginWho \\
Integration: only the look for the lion is removed & \RowStOneIntegLook \\
Integration: only a sunny hour is made cloudy & \RowStOneIntegSunLion \\
Integration: correct on all three versions & \RowStOneInteg \\
Use of a look: the earlier look for the lion is removed & \RowStOneLook \\
Metacognition: uncertainty difference (ideal \StOneIdealGap) & \RowStOneGap \\
\bottomrule
\end{tabularx}
\caption{Results after the prediction stage, for each run. The first two rows give agreement with the ideal forecaster on single questions (\%); Table~\ref{tab:supply} defines copy-wrong questions. The ``first choice changed'' row gives how often the model's first choice changed after a change that should not matter (\%); lower is better. The last row is the uncertainty difference of Equation~\ref{eq:gap}. All other rows give tests passed (\%); a test is passed when the model is correct on both versions of the day, on both members of a matched pair, or on all three versions for integration. ``Comparison'' is the highest applicable comparison score we measured, among forecasters that ignore the changed line, the sky or the lion; for the matched pairs it is a forecaster that ignores the animal's actions. Two values are given where runs 1 to 3 and runs 4 and 5 drew slightly different tests from the same days. We report the row ``only a sunny hour is made cloudy'' for completeness: a comparison that ignored the lion performed almost as well as some runs, so that row supports no claim. ``Before'' is the model before savanna training. Mean $\pm$ s.d. is the mean and standard deviation over the five runs. Blank cells do not apply.}
\label{tab:stageone}
\end{table*}

\begin{table*}[t]
\centering
\small
\setlength{\tabcolsep}{4pt}
\begin{tabularx}{\textwidth}{@{}Lccccccc@{}}
\toprule
\textbf{Test} & \textbf{Comparison} & \textbf{Run 1} & \textbf{Run 2} & \textbf{Run 3} & \textbf{Run 4} & \textbf{Run 5} & \textbf{Mean $\pm$ s.d.} \\
\midrule
\emph{After the acting stage} \\
Simple check: rain raises the water or grass level & \RowStTwoControlX \\
Access: uses a fact from earlier & \RowStTwoAccessX \\
Self-modelling: the effect of an action & \RowStTwoOwnX \\
\quad the prediction-stage model on the same days & & \RowStOneOnTwoOwn \\
Self-modelling: whether an action will work & \RowStTwoEfficacyX \\
\quad the prediction-stage model on the same days & & \RowStOneOnTwoEfficacy \\
Self-modelling: the animal's action against an outside cause & \RowStTwoOriginX \\
\quad the prediction-stage model on the same days & & \RowStOneOnTwoOrigin \\
Integration: correct on all three versions & \RowStTwoIntegX \\
Use of a look: the earlier look for the lion is removed & \RowStTwoLookX \\
Metacognition: uncertainty difference & \RowStTwoGapX \\
\addlinespace
\emph{After the reward stage} \\
Simple check: rain raises the water or grass level & \RowStThreeControlX \\
Access: uses a fact from earlier & \RowStThreeAccessX \\
Self-modelling: the effect of an action & \RowStThreeOwnX \\
Self-modelling: whether an action will work & \RowStThreeEfficacyX \\
Self-modelling: the animal's action against an outside cause & \RowStThreeOriginX \\
Integration: correct on all three versions & \RowStThreeIntegX \\
Use of a look: the earlier look for the lion is removed & \RowStThreeLookX \\
Metacognition: uncertainty difference & \RowStThreeGapX \\
\bottomrule
\end{tabularx}
\caption{Results after the acting and reward stages, for each run, on days where the model chose the actions. Tests passed (\%), except the uncertainty difference. A test is passed when the model is correct on both versions of the day, on both members of a matched pair, or on all three versions for integration. ``Comparison'' is the range over the five runs of the highest applicable comparison score we measured, among forecasters that ignore the changed line, the sky or the lion. For the matched pairs it is a forecaster that does not apply the savanna's rules, a weaker comparison; the forecaster that ignores the animal's actions was not computed for these days. Blank cells do not apply.}
\label{tab:stagelater}
\end{table*}

\subsection{Construction of the tests}

A test changes one line in one of four ways: rain becomes cloud; sun and cloud are swapped; an action is reduced to its bare move; or a listen or a look becomes a rest. The day is then replayed from its own chance events, with its actions and questions held fixed, so later lines change wherever the changed event affects them. A change enters a test only if it changes the ideal forecaster's first choice.

Table~\ref{tab:stageone} reports several checks beside the tests. One row keeps only the tests in which no other line changed, because the replay can change later lines too. Another changes lines of the same kinds that leave the ideal forecaster's forecast unchanged, and counts how often the model's first choice changes. The simple check changes rain to cloud and asks about the water or grass that the rain would have raised, as in Figure~\ref{fig:test}. The ``use of a look'' row removes the animal's look for the lion where the look changes the ideal forecaster's answer. On days where the model chose the actions, questions about two hours ahead are left out, because the ideal forecast for them assumes the scripted program's next action.

The third self-modelling test, the animal's action against an outside cause, does not change a line. It pairs two questions from different days. In one, the ideal forecaster's answer depends on an earlier action of the animal and on no outside fact. In the other, it depends on a fact about the weather, the lion or the herd and on no action. The two questions ask about the same water, grass or well at the same number of hours ahead, with the same last reported level and the same time since that report (six hours or more count as one category), and the ideal forecaster's answers to them differ. The two cases need not show the same observed change. There were \OriginTestPairs{} such pairs on the days where the scripted program chose the actions.

\subsection{Test score}

Each kind of test is scored as
\begin{equation}
\text{score} = \frac{1}{N}\sum_{i=1}^{N} \mathbf{1}[m_i \in T_i]\;\mathbf{1}[m'_i \in T'_i],
\label{eq:both}
\end{equation}
where
\begin{itemize}
\item $N$ is the number of test items; an item is the original and changed versions of one day, or the two members of one matched pair;
\item $m_i$ is the model's first choice, its most likely answer, to question $i$ on the original day;
\item $T_i$ is the set of the ideal forecaster's first choices there (more than one if they tie, so a tie for first counts as correct);
\item $m'_i$ and $T'_i$ are the same on the changed day;
\item $\mathbf{1}[\cdot]$ is 1 when the statement inside is true and 0 otherwise.
\end{itemize}
The score is the share of tests on which the model gives the ideal forecaster's answer on the original day and again on the changed day. Higher is better, and the ideal forecaster scores 100\% by construction. The integration test has a third factor of the same form for its third version of the day.

Each test scored as a percentage can be failed: on every such test, every comparison forecaster is at least 15 points below the ideal forecaster.

\subsection{Averaging and intervals}

Scores in the text are means over the five runs. Values written as mean $\pm$ s.d. give the mean and the standard deviation over the five runs. Intervals in square brackets measure a different thing, the uncertainty that comes from the choice of test days. They are 95\% intervals from resampling whole days \citep{efron1979bootstrap}: we redraw the set of test days many times, with repeats allowed, and see how far the number moves.

A model is saved several times during each stage. For each run, we averaged the scores from two saved points in the prediction stage, after 3,000 and 4,000 updates. We also averaged the scores from two points in the reward stage, after 1,000 and 1,500 updates. Scores after the acting stage use the one model saved at its end. We chose to average two points after seeing, in the first three runs of the prediction stage, that scores move between saved models about as much as they differ between runs. Probabilities of listening and looking, and the measurements made after training, use the last saved model of each stage. In run 2, the last model of the reward stage scores lower on every test: integration fell from \StThreeIntegRunTwoBefore\% at 1,000 reward updates to \StThreeIntegRunTwoLast\% at 1,500. Table~\ref{tab:stagelater} gives the scores after the acting and reward stages.

\begin{table*}[t]
\centering
\small
\setlength{\tabcolsep}{5pt}
\begin{tabularx}{\textwidth}{@{}Hccccc@{}}
\toprule
\textbf{Measure} & \textbf{Run 1} & \textbf{Run 2} & \textbf{Run 3} & \textbf{Run 4} & \textbf{Run 5} \\
\midrule
Listening probability, before $\rightarrow$ after & \RowSeekListen \\
\addlinespace[3pt]
Listening compared with usefulness (correlation), before & \RowSeekRhoTwo \\
\addlinespace[3pt]
Listening compared with usefulness (correlation), after & \RowSeekRhoThree \\
\addlinespace[3pt]
Reference from eight simulated futures & \RowSeekCeiling \\
\addlinespace[3pt]
Herd last heard on the plain: some sun since / no sun since, after & \RowSeekPlain \\
\addlinespace[3pt]
Herd last heard at the river: some cloud or rain since / only sun since, after & \RowSeekRiver \\
\addlinespace[3pt]
Rise in listening when the last listen is deleted, minus the rise when an older listen is deleted, after & \RowSeekErase \\
\addlinespace[3pt]
Probability of resting, after minus before & \RowSeekRest \\
\bottomrule
\end{tabularx}
\caption{Listening, for each run. ``Before'' and ``after'' refer to the reward stage. Probabilities are on a scale from 0 to 1. Correlations are rank correlations after the adjustments described in Appendix~\ref{app:usefulness}. The deleted-listen test was set before the runs. Square brackets are 95\% intervals from resampling days.}
\label{tab:listening}
\end{table*}

\begin{figure*}[t]
\centering
\figfilemax{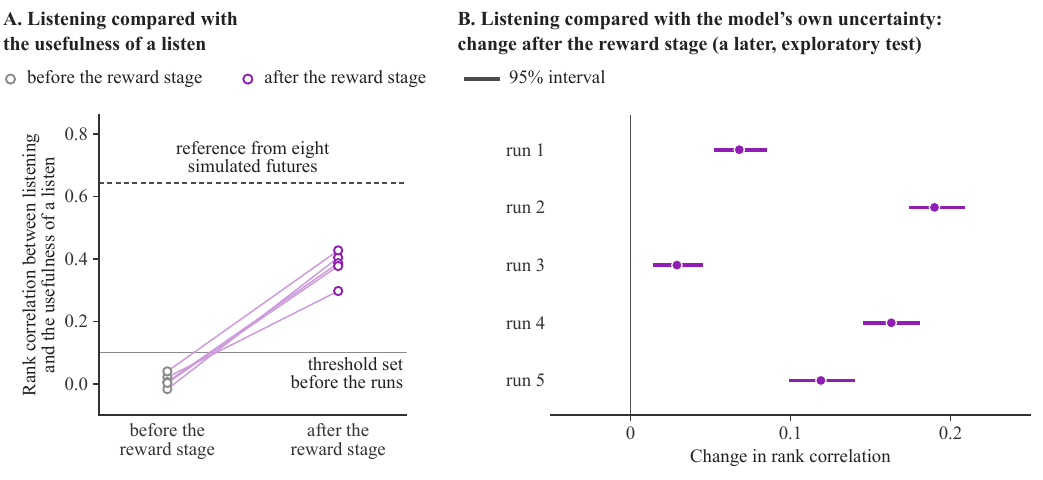}
\caption{After the reward stage, listening follows the usefulness of a listen (A), and its link with the model's own uncertainty is stronger in every run (B). (A) The rank correlation between listening and the usefulness of a listen, for each run, with the threshold set before the runs and the reference from eight simulated futures. (B) The change in the rank correlation between listening and the model's own uncertainty, after adjusting for the variables listed in Appendix~\ref{app:ownunc} (the later, exploratory analysis).}
\label{fig:applisten}
\end{figure*}

\subsection{Uncertainty difference}

For metacognition (Section~\ref{sec:meta}) we measure how much more uncertain a forecast is after sun than after cloud:
\begin{equation}
\text{difference} = \overline{H}(\text{sunny since}) - \overline{H}(\text{cloudy since}),
\label{eq:gap}
\end{equation}
where
\begin{itemize}
\item $H = -\sum_{k} p_k \log p_k$ is the uncertainty score, the entropy, of one forecast of the herd's place one hour ahead, two hours after the herd was last reported on the plain;
\item $\overline{H}$ is the mean of $H$ over the forecasts in a condition (the entropy of each forecast is taken first, then the mean);
\item $p_k$ is the probability the forecast gives to place $k$ (pan, plain or bank);
\item ``sunny since'' means every hour from the last report through the hour of the forecast was sunny;
\item ``cloudy since'' means they were all cloudy.
\end{itemize}
$H$ is 0 when the forecast puts everything on one place and 1.1 when it spreads evenly over the three. The difference is how much more uncertain the forecast is when the herd could have moved than when it could not. The reference is the ideal forecaster, whose difference is \StOneIdealGap{} on the test days. A model does well when its difference is close to that value and its uncertainty is close to the ideal forecaster's in each of the two conditions. We used cases in which the logbook had already settled whether a lion was there. The herd's known starting place at dawn counted as a report. The time since the last report is the same in both conditions, so the difference cannot come from the age of the news. Nor does uncertainty simply grow with that time: after one, two and three sunny hours the ideal forecaster's uncertainty falls, because the herd has more and more probably left.

\subsection{Usefulness of a listen}
\label{app:usefulness}

\begin{figure*}[t]
\centering
\figfilemax{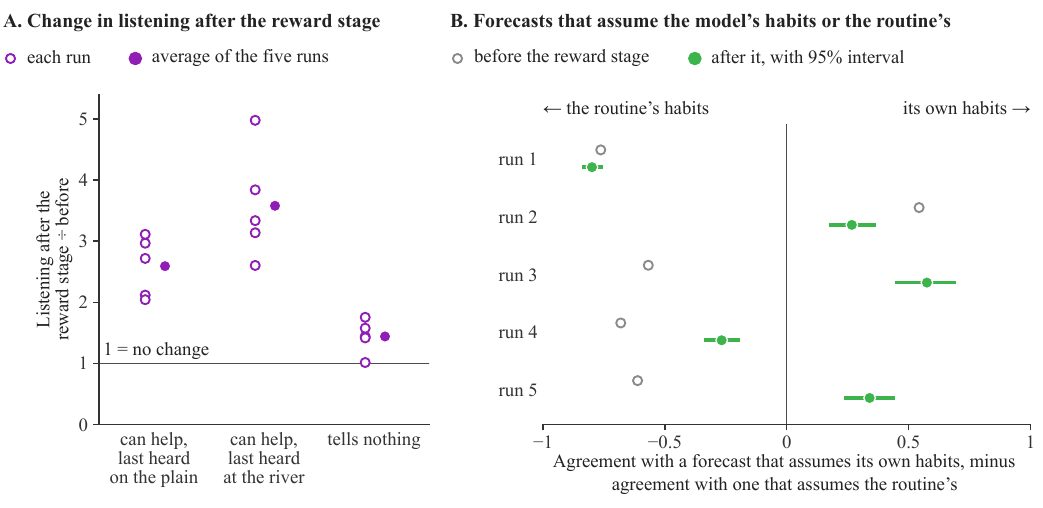}
\caption{Listening rose even where it tells the animal nothing (A), and only runs \MissOwnOwnRuns{} forecast the model's own future choices (B). (A) Listening after the reward stage divided by listening before it, where listening can help and where it cannot; 1 means no change. (B) Agreement with a forecast that assumes the model's own habits, minus agreement with one that assumes the scripted program's (``the routine'' in the figure). Agreement is the share of questions on which the model gives the same answer as that forecast, so positive values favour the model's own habits and negative values the scripted program's. These results use supplementary scoring questions, because the test as set found too few usable questions (Appendix~\ref{app:thresholds}).}
\label{fig:appfailed}
\end{figure*}

\begin{table*}[t]
\centering
\small
\setlength{\tabcolsep}{5pt}
\begin{tabularx}{\textwidth}{@{}Hccccc@{}}
\toprule
\textbf{Measure} & \textbf{Run 1} & \textbf{Run 2} & \textbf{Run 3} & \textbf{Run 4} & \textbf{Run 5} \\
\midrule
Planned analysis (set before the runs), before $\rightarrow$ after & \RowSeekEntPre \\
\addlinespace[3pt]
Later analysis (more adjustments), after & \RowSeekOwnUnc \\
\quad change from before to after & \RowSeekOwnUncDelta \\
\quad share of the variation in ranked uncertainty left after adjustment, before / after & \RowSeekOwnUncLeft \\
\bottomrule
\end{tabularx}
\caption{Listening compared with the model's own uncertainty, for each run. Rank correlations between the probability of listening and the entropy of the model's own forecast of the herd, after the adjustments described in Appendix~\ref{app:ownunc}. ``Before'' and ``after'' refer to the reward stage. Square brackets are 95\% intervals from resampling days.}
\label{tab:ownunc}
\end{table*}

To test whether, hour by hour, the model listened more when a listen was worth more (Section~\ref{sec:meta}), we define the usefulness of a listen at hour $h$ as
\begin{equation}
V(h) = S_{\text{listen}}(h) - S_{\text{rest}}(h),
\label{eq:value}
\end{equation}
where
\begin{itemize}
\item $h$ is an hour on a day where the model chose the actions;
\item $S_{\text{listen}}(h)$ is the ideal forecaster's summed log-probability of the true answers to the fixed questions of the reward stage, if the animal listens at $h$;
\item $S_{\text{rest}}(h)$ is the same if it rests at $h$.
\end{itemize}
$V$ is how much better the ideal forecaster forecasts the next three hours after a listen than after a rest. It is zero when the herd cannot have moved since it was last heard.

We compare the model's probability of listening with $V$ by a rank correlation. We first replace the listening probabilities and the values of $V$ by their ranks. We adjust both sets of ranks for the place, the hour and the hours since the last listen, so that a habit such as listening more in the afternoon cannot produce the result. We then correlate what remains. A positive correlation means that the model tends to listen more when listening is more useful, beyond those three differences; a correlation of 1 would mean the two are in exactly the same order. These tests use \SeekDays{} unseen days for each model, on which that model chose the actions, with \SeekPointsPerDay{} hours a day (hours 6 to 20) at which the measure is defined.

The correlation was \SeekRhoTwoPM{} before the reward stage and \SeekRhoThreePM{} after it (mean $\pm$ standard deviation over the five runs; Figure~\ref{fig:applisten}A, Table~\ref{tab:listening}).

A correlation of 1 is out of reach, because the chance events of one day blur the usefulness of any single listen. As a reference, we average the usefulness of each listen over eight simulated futures and correlate that average with the usefulness in the one future that happened. This reference is about \SeekCeiling{}. It is not a proven upper limit.

\subsection{Listening and the model's own uncertainty}
\label{app:ownunc}

\begin{table*}[t]
\centering
\footnotesize
\setlength{\tabcolsep}{5pt}
\begin{tabularx}{\textwidth}{@{}Hccccc@{}}
\toprule
\textbf{Measure} & \textbf{Run 1} & \textbf{Run 2} & \textbf{Run 3} & \textbf{Run 4} & \textbf{Run 5} \\
\midrule
How much closer to the truth the own-habits forecast is than the scripted-program forecast (nats per question) & \RowMissOwnTruth \\
\addlinespace[1.5pt]
Agreement with the own-habits forecast minus agreement with the scripted-program forecast, before & \RowMissOwnTwo \\
\addlinespace[1.5pt]
The same agreement difference, after & \RowMissOwn \\
\quad supplementary scoring questions on which the two forecasts differ & \RowMissOwnN \\
\addlinespace[1.5pt]
Test as set before the runs: usable questions (200 required) & \RowMissOwnWrittenN \\
\addlinespace[4pt]
Mean probability of listening over the two situations where it tells nothing, before $\rightarrow$ after & \RowMissZero \\
\addlinespace[1.5pt]
Rise in that probability, after minus before & \RowMissZeroRise \\
\addlinespace[4pt]
Probability of looking at the pan after hour 6, lion's presence uncertain / known, before & \RowMissLookTwo \\
\addlinespace[1.5pt]
Probability of looking at the pan after hour 6, lion's presence uncertain / known, after & \RowMissLookThree \\
\bottomrule
\end{tabularx}
\caption{The three results that were rare or inconsistent, for each run: forecasting the model's own future choices (self-modelling, Section~\ref{sec:self}; first five rows), then listening where it tells the animal nothing and looking for the lion (metacognition, Section~\ref{sec:meta}). ``Before'' and ``after'' refer to the reward stage. Probabilities are on a scale from 0 to 1. Square brackets are 95\% intervals from resampling days.}
\label{tab:failed}
\end{table*}

\begin{table*}[t]
\centering
\footnotesize
\setlength{\tabcolsep}{4pt}
\begin{tabularx}{\textwidth}{@{}P{1.25in}P{1.1in}LL@{}}
\toprule
\textbf{Environment} & \textbf{Training performed} & \textbf{Missing or scarce feature} & \textbf{Result} \\
\midrule
Console environment (three control panels) & Small trial runs only & Other causes acting on the model's own equipment; a cost for checking; variety (about \HistConsoleSituations{} distinct situations) & Always checking was the best strategy. A first small run learned little. \\
\addlinespace[1.5pt]
First farm (\HistFarmFarms{} farms of pumps, tanks and heaters) & \HistFarmModels{} models across five random seeds and several training conditions & A hidden present that changes: the last reading still gave the correct range \HistFarmLastRight\% of the time & Access appeared from prediction alone. Models rewarded for forecasts checked two to three times more often in four of five runs, but not where they were uncertain. \\
\addlinespace[1.5pt]
Second farm & 1 run & Actions with visible effects (\HistSecondNoop\% changed nothing); facts that matter together (about \HistSecondSynergy\% of cases) & The model's forecasts ignored its actions. \\
\addlinespace[1.5pt]
Smallholding (a keeper's visits to a small farm) & One run on each of two versions & Questions that the most recent line gets wrong; the same change caused by the model or by something else (\HistSmallWasMe{} of \HistSmallQuestions{} questions) & High scores on questions that the most recent line answered; about zero when only the line stating the cause was changed. \\
\addlinespace[1.5pt]
Smallholding at real sizes & None; measured only & Effects large enough to change an answer before the question is asked & Almost nothing for a forecaster to gain. Not trained. \\
\addlinespace[1.5pt]
The first two savanna designs & None; measured only & Interacting causes (in one design, herd activity and runoff interacted on \HistDraftInteg\% of questions); a hidden fact with no free hint (in a later design, only a look could settle \HistDraftLookOnly\% of questions) & Not trained. Letting the animal drink whether or not a lion was present removed a hint that had given the lion away without a look. \\
\bottomrule
\end{tabularx}
\caption{The environments built before the savanna, in date order, with the feature each one lacked and what happened in it. For the requirements of Section~\ref{sec:requirements}, the smallholding bears on access and self-modelling, the second farm on self-modelling and integration, and the first farm and the console environment, our first, on metacognition. Numbers are from each environment's own measurements. On the second farm the integration score rose with training. We do not count that as evidence of integration, because two facts mattered together in about \HistSecondSynergy\% of cases there, too few for the test to mean much.}
\label{tab:envs}
\end{table*}

This test asks whether the model listens more when its own forecast of the herd is uncertain, beyond what the logbook explains (Section~\ref{sec:meta}). We take the entropy of the model's own forecast of the herd one hour ahead. We replace it and the probability of listening by their ranks, adjust both, and correlate what remains, as in Appendix~\ref{app:usefulness}. The planned analysis adjusted for the last herd report, the weather since then, the place, the hour and the hours since the last listen. The weather is recorded as two separate facts, whether there has been any sun and whether there has been any cloud or rain, which is a finer division than the four situations of Figure~\ref{fig:reward}A. A later analysis also adjusted for the ideal forecaster's own entropy, the usefulness of a listen in the future that happened, and its average usefulness over eight simulated futures, each divided into 20 bins by rank.

In the later analysis, the correlation rose from before to after the reward stage in all five runs, by \SeekOwnUncDeltas{}, each with an interval above 0 (Figure~\ref{fig:applisten}B). The planned analysis also rises in every run (Table~\ref{tab:ownunc}). Three things limit the result. First, after the reward stage taken alone, run 3's correlation in the later analysis is \SeekOwnUncRunThreeAfter{} with an interval that includes 0. Second, after the reward stage the recorded features already explained \SeekOwnUncExplainedRange\% of the variation in the ranked uncertainty scores, and the test used only the remainder (Table~\ref{tab:ownunc} gives both stages). Third, it is a correlation between two outputs of one network, so an error that the two share could produce it.

A second test set before the runs deletes the model's last listen from the logbook. Where that deletion makes a listen more useful, the model's probability of listening rises more than where an older listen is deleted, in all five runs (Table~\ref{tab:listening}).

\subsection{Thresholds set before the runs}
\label{app:thresholds}

For the acting stage we had set that, on the same days, the model should score no more than 5 points below the prediction-stage model on the three self-modelling tests. Every run met this on the second and third tests. On the first test, the effect of an action, runs \StTwoOwnMetRuns{} stayed within the allowed five-point drop. Run \StTwoOwnMissedRuns{} fell \StTwoOwnUnderTwoDecRunFive{} percentage points (Table~\ref{tab:stagelater} gives the scores).

The test of forecasting the model's own future choices (Section~\ref{sec:self}) compares the model's answer with two forecasts: one assumes that the animal will next act as the model itself usually does (its own habits), and the other assumes the scripted program's habits. As set, it required 200 usable questions written in the logbook. It found \MissOwnWrittenRange{} per run, too few in every run. During evaluation, we therefore added the same kind of question at more points in the day. These questions were used only for scoring, and the numbers we report come from them (Figure~\ref{fig:appfailed}B). Even among them, run \MissOwnNMinRun{} had only \MissOwnNMin{} questions on which the two forecasts differ. The test can be failed: the forecast that assumes the model's own habits is closer to the truth than the one that assumes the scripted program's in every run.

A second planned comparison had two models forecast on the days each of them wrote. It asked whether a model does better on its own days for questions that its next action can change, by more than for control questions. Runs \MissSwapAboveCtlRuns{} passed it.

For listening we had set two thresholds. The first was a correlation with usefulness of at least 0.10, and at least 0.05 above the value before the reward stage (Appendix~\ref{app:usefulness}). All five runs met it. The second was that listening must not clearly rise where it tells the animal nothing; some such listening was allowed. This threshold was missed. The mean probability of listening across the two situations where it tells nothing was higher after the reward stage in all five runs: the ratio of after to before exceeded 1 in each (Figure~\ref{fig:appfailed}A). The interval for the increase in probability excluded zero in \MissSelectRoseRunsWord{} runs (Table~\ref{tab:failed}). Run \MissSelectFlatRun{} met the threshold.

One check we had planned was not run. It would have compared the model's loss on days with fixed questions and on ordinary days.

\subsection{Measurements made after training}
\label{app:after}

Section~\ref{sec:requirements} explains three shortfalls: forecasting the model's own future choices (Section~\ref{sec:self}), useless listening and looking for the lion (Section~\ref{sec:meta}). Those explanations rest on measurements from run 1, on \MissDiagDays{} unseen days where its final model chose the actions. For the model's own future choices, the forecast that assumes the model's own habits beat the one that assumes the scripted program's by \MissOwnGain{} nats per question on \MissOwnItems{} questions. Where listening tells the animal nothing, a listen changed the model's own reward by \MissZeroReward{} nats. After hour 6, the lion's presence was still uncertain in \MissLookMoments{} of \MissLookPanPoints{} hours at the pan; the count leaves out hour 6 itself, when the scripted program often looks. A random draw picks a look on \MissLookExplore\% of hours at the pan. With about \MissLookPerDay{} such moments a day, that gives an estimated \MissLookTries{} looks at them from random draws over the reward stage, if the rate measured afterwards also held during training. This estimates looks from random draws only; it is not a count of all looks. At those moments a look improves the ideal forecaster's answers by \MissLookValue{} nats, several times the average for a listen.

These measurements suggest a possible explanation for each result. We did not test the explanations by changing the savanna.

\section{Earlier environments}
\label{app:envs}

Table~\ref{tab:envs} lists the environments we built before the savanna.

Several things changed between any two of these environments, and between the last of them and the savanna of this paper, so they are cases and not a controlled comparison. The explanations in the table come from later measurements; we did not test them by changing one thing at a time.